# Microglia deliver the seeds and diffusion delivers most of the mass: a model of amyloid-β propagation into neural grafts

**Andrey V. Kuznetsov**

*Department of Mechanical and Aerospace Engineering, North Carolina State University, Raleigh, NC 27695-7910,* USA. Email: avkuznet@ncsu.edu

## Abstract

When host microglia carry amyloid-β (Aβ) into a neural graft, they bring material that could start a deposit. Must they also carry most of the Aβ that the deposit later contains? We address this question with a spatial reaction–diffusion model of wild-type cortical grafts in 5xFAD mice. The model follows soluble Aβ, deposited mass, deposit number, microglia, their intracellular cargo and an injury signal. It conserves Aβ mass, converts deposits into the stained area seen in tissue sections and is calibrated to published measurements. In the calibrated model, microglia account for 10.5% of cumulative net Aβ entry into the graft by 4 weeks and 15.4% by 16 weeks. Diffusion of soluble Aβ supplies the rest. Yet when cells can migrate but can neither take up nor release cargo, deposition stays below detection for 16 weeks. Microglia thus initiate deposits, and soluble Aβ supports their growth. This distinction explains how removing microglia can lower the amyloid load even though diffusion supplies most of the Aβ. When we apply the 87% reduction in graft microglial density measured in Irf8-deficient mice to both the host and the graft, the model predicts a 4-week graft load ratio of 0.258 relative to control, close to the measured ratio of 0.244 ± 0.061. The predicted load depends on how much cargo microglia carry into the graft over those 4 weeks. Even at the same final microglial density, the predicted load falls to 0.05 of control if microglia migrate more slowly and rises to as much as 1.0 if the host keeps more of its microglia. The amyloid load thus depends on the history of cargo delivery, which a final cell count does not capture. These conclusions are conditional on slow spontaneous nucleation and on the assumed imaging readout. The model predicts that released cargo precedes deposit enlargement at the same site. Following that sequence and measuring deposit number and size would test this prediction.

# 1 Introduction

A wild-type neural graft placed in a brain with amyloid pathology offers a way to ask where a new amyloid deposit comes from. In the transplantation experiments of d’Errico et al. [1], the 5xFAD host expressed human amyloid precursor protein (APP) and mutant presenilin-1. The embryonic cortical graft had neither its own microglia nor a local source of the human Aβ/APP signal recognized by the 6E10 antibody. Host microglia entered the graft carrying amyloid-β (Aβ), and the graft acquired amyloid deposits. Reducing microglial abundance or altering microglial function reduced graft deposition. From here on, “cell” means a microglial cell unless we say otherwise. What role did the incoming cells play in building those deposits?

Consider one Aβ-bearing cell at the graft rim. If it releases an aggregate on which soluble Aβ can assemble, its cargo can initiate a deposit. Each subsequent increment of growth could then draw on soluble Aβ that diffused across the boundary. Both routes can operate throughout the experiment. Their contributions can differ because the amount of material needed to start a deposit can be small compared with the amount it eventually contains.

To follow this sequence, we draw on models of primary nucleation, elongation and secondary nucleation [2], of local diffusion and aggregation [3] and tissue pathology [4], and of spread along brain connections [5–7]. Models of microglia describe uptake and degradation [8], clustering [9], clearance and inflammation [10], and associations with regional tau spread [11]. Agent-based [12] and nonspatial multicellular models [13] also represent uptake. For the graft experiment, the fate of Aβ after uptake is especially important. We keep track of it as cargo so that uptake in the host, movement into the graft and release at a new site can have distinct consequences.

We use the same model to answer two questions. How much Aβ crosses the graft boundary in cells, and how much crosses in soluble form? Then, if cells can still migrate but can no longer take up or release Aβ, will a deposit become visible? For the first question, we use a mass balance to calculate net Aβ entry by each route. For the second, we switch off the uptake and release of Aβ by microglia, which together we call cargo handling, and ask whether deposits can still form and grow at the rates assumed in the model.

Starting a deposit and supplying its mass are different roles. A similar difference arises in biological invasions, where a few arriving individuals can establish a new population that then grows locally [14]. Microglia have also been implicated in tau propagation [15]. The graft lets us separate these roles because the host supplies the Aβ and the graft boundary marks the edge of the initially unaffected tissue.

The experiments provide three observations against which to examine this account. They show where host cells go, how much of the graft stains for amyloid and how that area changes when microglia are depleted. All three observations are read from microscope images of stained tissue sections. Each image shows where microglia and stained amyloid were when the tissue was fixed. It does not show how much Aβ a deposit contains or whether that Aβ arrived inside a cell or by diffusion. Before comparing a transport mechanism with these observations, we therefore state which conclusions the images support and which they leave open.

The paper follows the question from experiment to mechanism and then to tests. Section 2 identifies what the graft experiments establish and what they leave unresolved. Sections 3 and 4 define the model and separate measured inputs, fitted quantities and assumptions. Section 5 asks whether the model can produce microglia-dependent deposition with predominantly diffusive mass delivery and then examines its agreement with the experiments. Sections 6 and 7 identify the measurements needed to test this explanation and the assumptions that most limit it.

## 2 What the graft experiments reveal about transport

All experiments considered here were reported by d’Errico et al. [1]; we present no new experiments. These authors injected approximately 20,000 wild-type embryonic cortical cells in 3 µL into each hemisphere of 9–10-week-old 5xFAD mice. The grafted cells could have included microglia of their own. In a separate experiment to test this possibility, the authors transplanted cells from mice whose microglia carry a green fluorescent label into recipients whose microglia carry a red one. They found no green cells in the graft, so the microglia in the graft had migrated from the host. These microglia concentrated near the graft boundary and were more abundant at 2 weeks than at 4 weeks. Amyloid staining was also strongest near the boundary, and graft burden increased between successive observations at 2, 4 and 16 weeks. The source paper illustrates plaques at 4 weeks, but its measurements already show a small area stained by the 6E10 antibody at 2 weeks. The experiment therefore does not establish 4 weeks as the time of first deposition.

Removing cells and changing what cells carry had distinguishable experimental consequences. In Irf8-deficient mice ($Irf8^{-/-}$), which lack a gene that microglia need to function normally, both microglial density and stained area fell in the graft. The host cortex also had fewer plaque-associated microglia and less intracellular Aβ (source Fig. 2 and Extended Data Fig. 6). The control mice for the $Irf8^{-/-}$ grafts carried one working copy of the Irf8 gene ($Irf8^{+/-}$), whereas the control mice in the laser-lesion experiment (§3.6) carried two ($Irf8^{+/+}$). We refer to both groups as controls. Treatment with BLZ945, a CSF1R inhibitor that depletes microglia, began 3 days before grafting and continued for 30 days. It reduced graft microglial density by approximately 87%. In aged and Cx3cr1-deficient ($Cx3cr1^{-/-}$) recipients, graft amyloid was lower even though graft cell density stayed close to control. Thus a final cell count gives only part of the information needed to explain graft burden.

Imaging provides the most direct evidence for the cellular route. In living 5xFAD cortex, Aβ-containing microglia moved toward a focal laser injury over 24 h. In co-cultured slices, they crossed from aged 5xFAD tissue into young wild-type tissue (source Fig. 3 and Extended Data Fig. 9). These observations trace cargo to a new location. Its fate after arrival, including the probability that a released aggregate starts a deposit, remains open.

## 3 From Aβ crossing the boundary to a deposit visible in a section

Figure 1a follows Aβ transfer along two paths. A soluble molecule can diffuse directly into the graft. A molecule taken up in the host can cross inside a microglial cell, where it may be degraded or released. Once released, insoluble cargo can start a deposit, and soluble Aβ from either route can add to it. A tissue section records the area occupied by visible deposits. We therefore track where the mass goes and how many sites share it.

### 3.1 The graft, its host and the quantities tracked

We measure distance $r$ from the center of a spherical graft of radius $R_g$. The graft occupies $0 \leq r < R_g$ and its host shell extends to the outer boundary $R_{\text{out}}$. This geometry lets us describe each point in the graft by its depth below the host–graft boundary. It also lets us add up flux over the entire graft surface. Individual grafts have irregular outlines (§7.3). Table 1 defines the six local quantities shown in Fig. 1a.

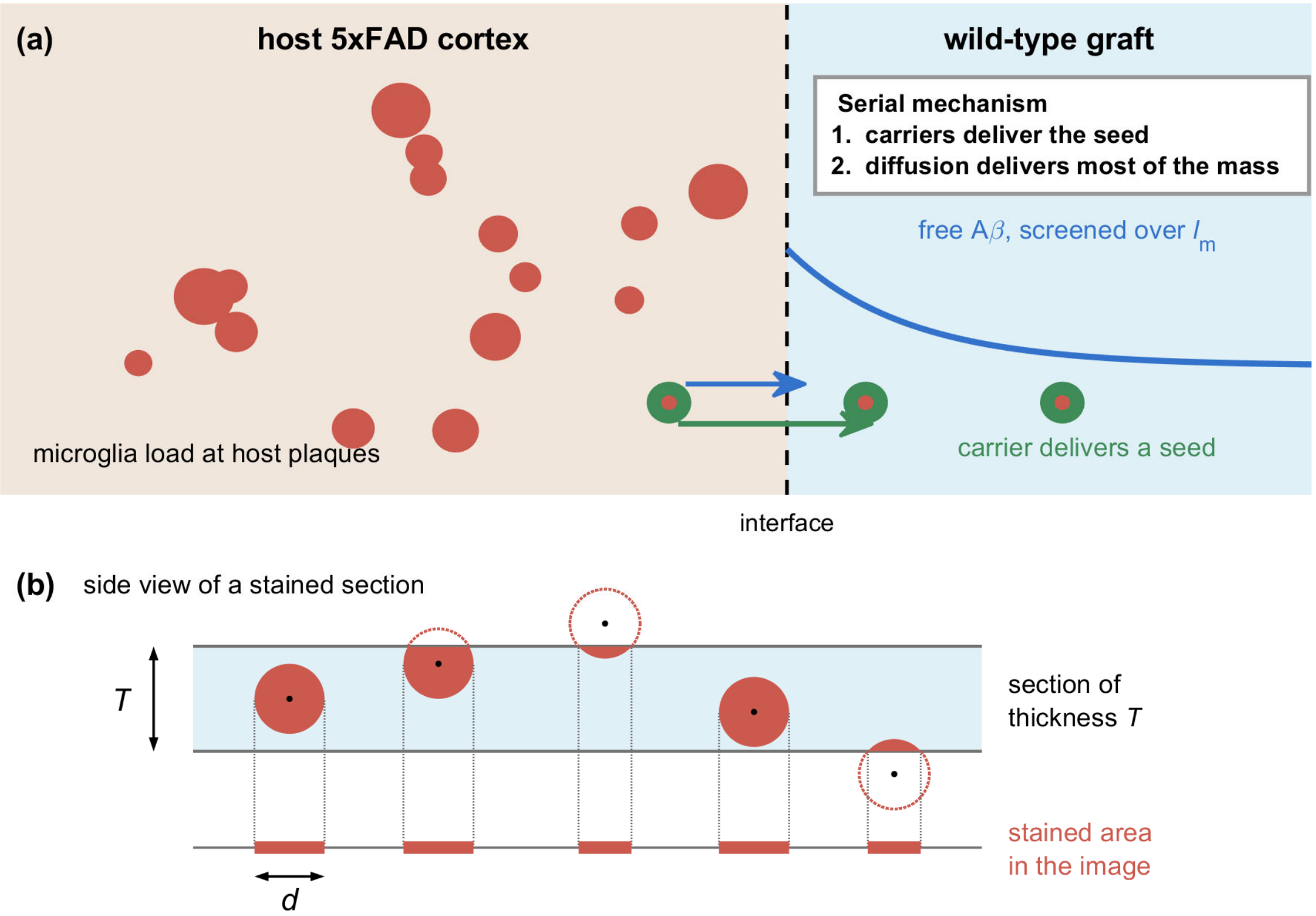

**Figure 1.** (a) Transport and deposition in the model. Soluble Aβ diffuses from the host into the initially deposit-free graft. Host microglia take up Aβ, migrate and release cargo. Release of insoluble cargo and homogeneous nucleation can initiate deposits. Soluble Aβ then supports growth. Both transport routes operate concurrently. Their relative contributions to initiation and net mass delivery emerge from the adopted parameters rather than being imposed from the experiments. (b) Geometry behind the observation rule, Eq. (14): a tissue section of thickness $T$ seen from the side, with spherical deposits of diameter $d$. Dots mark deposit centers. A deposit centered inside the section appears as a full stained disc in the image; a deposit centered outside contributes only the cap lying within the section. Dotted outlines show the parts removed by sectioning.

**Table 1.** The six fields of the model, with their meanings and units.

| Symbol | Meaning | Units |
| --- | --- | --- |
| $m(r,t)$ | free, diffusible 6E10-reactive Aβ (effective soluble pool) | dimensionless; common Aβ reference scale |
| $F(r,t)$ | deposited, immobile 6E10-reactive fibrillar Aβ | dimensionless; common Aβ reference scale |

| Symbol | Meaning | Units |
| --- | --- | --- |
| $b(r,t)$ | 6E10-reactive Aβ internalized by microglia | dimensionless; common Aβ reference scale |
| $v(r,t)$ | microglial density | dimensionless; 1 is the homeostatic density |
| $s(r,t)$ | injury-derived chemoattractant | arbitrary |
| $c(r,t)$ | effective number density of deposit initiation sites | $mm^{-3}$ |

Three fields track Aβ mass in different compartments. At each radius, $m$ is soluble extracellular Aβ, $F$ is deposited Aβ and $b$ is cargo inside microglia, all per unit tissue volume. We divide each by the same reference concentration, the soluble level in host tissue without deposits or uptake, so that a transfer out of one pool adds the same amount to another. We refer to these dimensionless values as model units; $F = 1$, for example, means deposited Aβ at the reference concentration. Three further fields describe the biological setting. Microglial density $v$ is expressed in units of $3.2 \times 10^4$ cells $mm^{-3}$, making $\beta = b/v$ the cargo per unit normalized cell density. Deposit density $c$ is the number of deposits per $mm^3$; each deposit grows from one initiation site. The ratio $F/c$ is therefore the mean mass of one deposit, expressed as a normalized concentration multiplied by a volume. The injury signal $s$, in arbitrary units, directs cell migration.

The mass balance follows host-derived Aβ associated with the human-specific 6E10 readout. Endogenous murine Aβ, APP processing and differences among soluble monomers and oligomers lie outside this representation.

## 3.2 Governing equations

### 3.2.1 How soluble Aβ reaches and enlarges a deposit

The host is the only local source of newly produced Aβ. Once in the extracellular fluid, soluble Aβ can diffuse down its concentration gradient. Clearance, uptake by cells and incorporation into aggregates all compete for it. Cargo release can replenish it. Equation (1) balances these processes for the soluble level $m$.

$$\frac{\partial m}{\partial t} = \frac{1}{r^2} \frac{\partial}{\partial r}\left(r^2 D_m \frac{\partial m}{\partial r}\right) + q_0 H(r - R_g) - \lambda_m m - g - U_m + \rho k_r b - k_1 m^2 \tag{1}$$

The first term on the right-hand side of Eq. (1) is diffusion of soluble Aβ in the radial direction. All quantities depend only on the radius $r$ and the time $t$, and the factors $r^2$ and $1/r^2$ arise because the area of a spherical surface is proportional to $r^2$. The diffusivity $D_m$ sets how rapidly soluble Aβ spreads. The second term is the production of new soluble Aβ by host cells. The step function $H(r - R_g)$ equals one in the host ($r > R_g$) and zero in the graft ($r < R_g$). Soluble Aβ is therefore produced at the constant rate $q_0$ everywhere in the host and is not produced in the graft, because the grafted tissue is wild-type. Clearance removes soluble Aβ at rate $\lambda_m m$. Clearance stands for all processes that remove soluble Aβ from the extracellular fluid and that the model does not treat separately, such as enzymatic breakdown, transport into the blood and drainage with the interstitial fluid; the measured rate $\lambda_m$ is their sum. Of the remaining losses, $g$ feeds existing deposits [Eq. (2)], $U_m$ enters microglia [Eq. (9)] and $k_1 m^2$ represents the direct formation of deposited material from solution, a process we call homogeneous nucleation. Cargo released at rate $k_r$ returns a fraction $\rho$ to solution. Transfer rates such as $g$ and $U_m$ have units of normalized concentration per day and enter the receiving pool with the opposite sign.

What changes when a soluble molecule encounters a deposit? It can attach to an existing fibril, or it can contribute to aggregation catalyzed by a fibril surface. We combine these routes in the growth rate $g$. Their common factor $S$ measures how much deposited material is accessible for growth.

$$g = (k_a \, m + k_2 \, m^2) \, S \tag{2}$$

$$S = \frac{F}{1 + \left(\frac{F}{c \, m_c}\right)^{1/3}} \tag{3}$$

The elongation coefficient $k_a$ weights the growth term that is linear in the soluble concentration $m$. The coefficient $k_2$ weights a contribution quadratic in $m$, representing local mass growth associated with secondary nucleation. Both terms scale with $S$, an effective surface in model units. In this description, material formed on an existing surface adds to that deposit’s mass. Equation (11) separately counts initiation at new sites.

Accessibility depends on how the mass is distributed. At fixed deposit number density $c$, adding mass $F$ raises the mean mass $\mu = F/c$. A small deposit is loose, and soluble Aβ reaches nearly all of its material. A large deposit is compact, and soluble Aβ reaches only its outer layer. The parameter $m_c$ is the mass at which a deposit changes from loose to compact. We call it the compaction mass. When $\mu$ is much smaller than $m_c$, $S$ approaches $F$. When $\mu$ is much larger than $m_c$, $S$ approaches $F$ times the cube root of $m_c/\mu$. When $\mu$ equals $m_c$, half the deposited mass is accessible. Equation (3) interpolates between these two limits. Because the model does not follow individual deposits, it treats all deposits at a given location as having the same mass, the local mean $\mu = F/c$. Variation in deposit size and in fibril shape is not represented. We set $S$ to zero in empty tissue, where both $F$ and $c$ are zero.

### 3.2.2 What determines where a microglial cell delivers cargo?

A microglial cell can wander at random across the graft boundary or move preferentially toward the injection injury in the graft. The flux of microglia $J_\nu$ includes both movements. The number of microglia at a location can also change through cell division, cell death and departure from the tissue. We do not model these processes individually. We describe their net effect with a carrying capacity $K_\nu(r)$. It is the microglial density that the tissue at radius $r$ maintains when undisturbed: the density at which cell division balances cell death and departure. Where the density $\nu$ is below $K_\nu$, division dominates and $\nu$ rises; where $\nu$ is above $K_\nu$, loss dominates and $\nu$ falls. The carrying capacity is not an upper limit: cells drawn in by the injury signal can raise $\nu$ above $K_\nu$ for a time, and the excess is then lost. We take $K_\nu$ to be the homeostatic density $\nu_0$ in the host and a fraction $f_{\nu,\text{graft}}$ of that value in the graft; we call the latter the graft capacity. Equations (4)–(6) distinguish movement of cell bodies from changes in the number present locally.

$$\frac{\partial \nu}{\partial t} = -\frac{1}{r^2} \frac{\partial}{\partial r}\left(r^2 J_\nu\right) + g_n \nu \left(1 - \frac{\nu}{K_\nu(r)}\right) \tag{4}$$

$$J_\nu = -D_n \frac{\partial \nu}{\partial r} + \nu V \left(1 - \frac{\nu}{\nu_{\text{max}}}\right) \tag{5}$$

$$V = \chi_s \frac{\partial s}{\partial r} \tag{6}$$

In Eqs. (4)–(6), the flux $J_\nu$ and the drift velocity $V$ are radial and are positive when directed outward, away from the graft center. The first term on the right-hand side of Eq. (4) is the net gain of cells at radius $r$ through this flux. The random-motility coefficient $D_n$ sets how quickly cells disperse. The chemotactic sensitivity $\chi_s$ converts the gradient of the injury signal $s$ into the drift velocity $V$ of Eq. (6). Crowding reduces this drift until it stops at density $\nu_{\text{max}}$. The last term of Eq. (4), which we call the logistic term, represents the combined effects of proliferation, loss and departure. Its rate constant $g_n$ (0.05 $\text{day}^{-1}$, Table 3) is the net rate at which the cell population grows, per cell (division minus death and departure), where the density $\nu$ is far below the carrying capacity $K_\nu(r)$. It also determines how quickly $\nu$ returns to $K_\nu$: a difference between the two falls to about 37% of its initial value over the time $1/g_n = 20$ days. The logistic term changes the number of cells but not the Aβ they carry, so the model needs a rule for that Aβ. A cell that dies in place leaves its Aβ where it was, and neighboring microglia can take it up. A cell that moves away takes its Aβ with it. Equation (4) does not distinguish the two cases. In the baseline calculation, the Aβ of the removed cells stays in the local intracellular pool $b$, as if neighboring cells took it up at once and completely. Section 7.4 tests the other rule, in which the Aβ is removed with the cells.

Damaged tissue releases nucleotides such as ATP. Microglia detect these signals through purinergic receptors and move toward their source [16]. The injury signal $s$ represents a cue of this kind. We use Keller–Segel chemotaxis [17] to describe cell-body migration up the signal gradient. The drift in Eq. (6) approximates population movement and omits process extension, bulk fluid flow and retention by host plaques. The variable $b$ is the concentration of Aβ held inside microglia: the amount of intracellular Aβ per unit volume of tissue, in model units. It is not the concentration inside a single cell. Intracellular Aβ moves with the cells and undergoes the same drift and random motility. Equation (7) balances this transport against what the cells take up, degrade and release along the way.

$$\frac{\partial b}{\partial t} = -\frac{1}{r^2} \frac{\partial}{\partial r}\left(r^2 J_b\right) + U_m + U_F - (k_d + k_r)\, b \tag{7}$$

$$J_b = -D_n \frac{\partial b}{\partial r} + b\, V \left(1 - \frac{\nu}{\nu_{\max}}\right) \tag{8}$$

$$U_m = k_u\, \nu\, m\, \Psi, \quad U_F = \varphi\, k_p\, \nu\, S\, \Psi, \quad \Psi = \max\left(1 - \frac{\beta}{\beta_{\max}}, 0\right) \tag{9}$$

For a cell approaching the boundary, two rates determine how long its cargo remains available for delivery. Degradation at rate $k_d$ removes it from the Aβ balance. Release at rate $k_r$ returns it to the extracellular space. The cargo flux $J_b$ in Eq. (8), which is also radial and positive when directed outward, carries the remaining cargo with the cell population. In Eq. (9), $k_u$ controls uptake from the soluble pool, $U_m$, and $k_p$ controls uptake from accessible deposits, $U_F$. Both uptake rates increase with local cell density $\nu$. The factor $\Psi$ limits how much Aβ a cell can hold. It depends on the cargo per carrier, $\beta = b/\nu$, the intracellular Aβ $b$ divided by the local microglial density $\nu$. We call microglial cells carriers because they transport Aβ. The model treats all microglia alike. Uptake falls as $\beta$ approaches the capacity $\beta_{\max}$ and stops when $\beta$ reaches it. The factor $\Psi$ is thus not prescribed: the model computes it at each location and time from $b$ and $\nu$, and its only prescribed parameter is the assumed capacity $\beta_{\max}$ (Table 3). Tissue measurements of intracellular burden reflect all of these processes together.

The dimensionless multiplier $\varphi$ allows fibrillar uptake to vary across conditions. A control cell has $\varphi = 1$. Disabling fibrillar uptake sets $\varphi = 0$, and a value above one enhances it. For aged recipients, we estimate $\varphi$ from an *ex vivo* measure of intracellular cargo (§4). Using that measurement as a proxy for uptake is an explicit assumption.

### 3.2.3 How released cargo can start a new deposit

Once a cell releases its cargo, the fraction $\rho$ returns to solution. The remainder enters the deposited pool at the release site. The variable $F$ is the deposited Aβ per unit tissue volume, in model units. Its local mass balance, Eq. (10), combines this release of insoluble cargo with growth, homogeneous nucleation and fibrillar uptake.

$$\frac{\partial F}{\partial t} = g + (1 - \rho)\, k_r\, b + k_1\, m^2 - U_F \tag{10}$$

A gain in $F$ can have two different meanings in a section. Growth at rate $g$ adds material where a deposit already exists. Insoluble cargo release at rate $(1 - \rho)\, k_r\, b$ and homogeneous nucleation at rate $k_1\, m^2$ can also put deposited material into previously empty tissue. Microglial uptake $U_F$ removes accessible material. To decide how many deposits share the resulting mass, we need a second balance for $c$, the number of deposit initiation sites per $mm^3$ of tissue. Each site is a place where a deposit has started.

We express seeding efficiency through $m_{\text{seed}}$, the effective seeding yield: the average mass of insoluble Aβ that cells must release to start one new deposit at low site density. A larger value means that fewer deposits start per unit of released cargo. Some released aggregates fail to start a deposit. For example, cells may take up an aggregate again before it can grow. The value of $m_{\text{seed}}$ includes the material that fails in this way, so it is not the mass of a single aggregate. Counts of intracellular Aβ clusters (Extended Data Fig. 4d of d’Errico et al. [1]) give neither the mass of a released cluster nor the probability that it starts a deposit, so we fit this parameter. We allow material nucleated directly from solution to produce $\sigma$ times as many sites per unit mass. The saturation density $c_{\text{sat}}$ sets the upper limit on distinguishable sites. Equation (11) gives the rate at which new sites appear.

$$\frac{\partial c}{\partial t} = \frac{(1 - \rho)\, k_r\, b + \sigma\, k_1\, m^2}{m_{\text{seed}}} \left(1 - \frac{c}{c_{\text{sat}}}\right) \tag{11}$$

Dividing the weighted mass source in Eq. (11) by $m_{\text{seed}}$ converts released or newly nucleated material per unit volume per day into sites per unit volume per day. The factor $1 - c/c_{\text{sat}}$ is close to one in a sparsely seeded region. As the density of occupied sites approaches $c_{\text{sat}}$, more of the added material enlarges existing deposits and fewer new centers form. Equation (11) has no loss term, so $c$ never decreases. A site, once started, is counted from then on, even if microglia later remove some or all of the deposit that grew there. Thus $c$ is the number of sites started up to a given time, not the number of deposits present at that time. A count of plaques in tissue gives the second number. The two agree only if few plaques disappear or merge with their neighbors, and this should be checked before $c$ is compared with plaque counts.

The injection injury drives recruitment through a signal $s$ that spreads and decays:

$$\frac{\partial s}{\partial t} = D_s \frac{1}{r^2} \frac{\partial}{\partial r}\left(r^2 \frac{\partial s}{\partial r}\right) - \lambda_s\, s + Q_0\, H(R_g - r) \exp\left(-\frac{t}{\tau_s}\right) \tag{12}$$

The signal spreads with diffusivity $D_s$ and decays locally at rate $\lambda_s$. Its source inside the graft starts at strength $Q_0$ and wanes on the timescale $\tau_s$ as the injection injury subsides. Since the signal has arbitrary units, $Q_0$ sets its scale. Cells respond to its spatial gradient through $\chi_s$ in Eq. (6).

The three Aβ balances now give a simple accounting test. Uptake lowers an extracellular pool by exactly what it adds to cargo. Release and aggregation likewise move mass between pools. When we add Eqs. (1), (7) and (10), those transfers cancel. Production, clearance, intracellular degradation and transport across the boundary remain. This cancellation is what allows us to calculate each route’s contribution to graft delivery (§3.5).

## 3.3 How a deposit becomes visible in a tissue section

At transplantation, the host supplies the cells and the host-derived Aβ pools. The graft starts empty of all five quantities in Eq. (13), and the injury signal starts at zero throughout. We impose zero flux at the graft center by symmetry and at the outer edge of the host shell.

$$v = v_0,\ b = b_h,\ F = F_h,\ c = c_h,\ m = m_h \quad \text{in the host;} \quad \text{all zero in the graft} \tag{13}$$

In Eq. (13), $\nu_0$ is the homeostatic microglial density, and the subscript $h$ marks initial host values. We call the mice that received grafts at 9–10 weeks of age young recipients, to distinguish them from the aged recipients (8–11 months old) discussed in §5.4. d’Errico et al. [1] describe the young recipients as pre-depositing, that is, as not yet having amyloid deposits. We nevertheless initialize the host with a small assumed burden equivalent to 0.20% stained area and a normalized soluble level $m_h = 0.4$. Neither value was measured in the graft recipients, so both are uncertain (§7.3).

The experiments measured the percentage of tissue area that stained with the 6E10 antibody in sections 25 µm thick. The model gives a different pair of quantities, the deposited mass $F$ and the number density of deposits $c$. To predict the stained area from them, we convert the local values to a stained area and average over the graft volume $V_g$. This yields the percentage of stained area $A_{\text{obs}}$ in Eq. (14).

$$A_{\text{obs}}(t) = \frac{1}{V_g} \int_{\text{graft}} \kappa\, c^{1/3}\, F^{2/3}\, \psi\left(\frac{F}{c}\right)\, \mathrm{d}V, \quad \psi(\mu) = \frac{1}{1 + \left(\frac{\mu_{\text{det}}}{\mu}\right)^3} \tag{14}$$

Equation (14), which we call the observation rule, assigns little stain to a small or faint deposit even when it already contains Aβ. The product $\kappa\, c^{1/3}\, F^{2/3}$ is the percentage of the section area covered by deposits; the next paragraph derives it. The factor $\kappa$ is not fitted: we fix it by requiring that Eq. (14) return the assumed initial host burden, 0.20% stained area, when applied to the initial host values of $F$ and $c$ (Table 3). The visibility factor $\psi$, the fraction of a deposit’s projected area that is registered as stained, rises from 0.11 at half the mass $\mu_{\text{det}}$ to 0.89 at twice $\mu_{\text{det}}$; we call $\mu_{\text{det}}$ the half-visibility mass, the deposit mass at which $\psi = 0.5$. At baseline, we assume $\mu_{\text{det}} = 10\, m_{\text{seed}}$, so a deposit of mass $m_{\text{seed}}$ must grow tenfold to become half visible. The integrand is zero in empty tissue. Both the threshold and the steepness of the visibility curve are assumptions about imaging.

The geometric part of Eq. (14) comes from projecting spherical deposits through a tissue section (Fig. 1b). Consider deposits of diameter $d$ and number density $c$ in a section of thickness $T$, viewed along an axis perpendicular to the section. A deposit whose center lies inside the section appears in the image as a full disc of area $(\pi/4)\, d^2$. A unit area of the image has $c\,T$ such deposits beneath it, so they cover the fraction $c\,T\,(\pi/4)\, d^2$. A deposit whose center lies outside the section, at a distance $h$ smaller than $d/2$ from the nearer face, contributes only a cap, which appears as a smaller disc of area $\pi\,(d^2/4 - h^2)$. Adding these discs over all distances $h$ from 0 to $d/2$, on both sides of the section, gives the fraction $c\,(\pi/6)\, d^3$. If the discs do not overlap, the expected area fraction is the sum of the two contributions, $c\,(\pi/4)\, d^2\,(T + 2d/3)$. Each deposit has the mean mass $F/c$, and the mass of a compact deposit is proportional to $d^3$, so $d^2$ is proportional to $(F/c)^{2/3}$. The first contribution is therefore proportional to $c\,(F/c)^{2/3} = c^{1/3}\, F^{2/3}$, and the second to $F$. Equation (14) retains only the first contribution and collects its constants of proportionality in $\kappa$: the thickness $T$, the factor $\pi/4$, the constant relating deposit mass to diameter and the factor of 100 that gives a percentage. Neglecting the second contribution assumes that deposits are much smaller than the section thickness. That approximation holds early in the simulation but becomes inaccurate later. Section 7.1 compares it with the full relation and with the planar limit $T = 0$.

For the graft, we initially count extracellular deposits alone. Because 6E10 can also stain Aβ inside microglia, we examine the consequences of including that signal in §7.1. The experiments report microglial density as the number of cells per $mm^2$ of tissue section. To compare the model with these counts, we multiply its density of microglia, in cells per $mm^3$, by the section thickness of 25 µm. The homeostatic density of $3.2 \times 10^4$ cells $mm^{-3}$, for example, corresponds to 800 cells per $mm^2$ of section. This conversion neglects the size of the cells and any bias in counting them.

## 3.4 How far can soluble Aβ and intracellular cargo travel?

Clearance removes soluble Aβ at the rate $\lambda_m\, m$, so a soluble Aβ molecule stays in the extracellular fluid for about $1/\lambda_m$, approximately 3 h, before it is cleared. We call $1/\lambda_m$ the clearance time. Graft colonization and deposit growth take weeks. The soluble concentration profile therefore settles within hours to the shape set by the current distributions of cells and deposits, and then follows their slow changes. In that profile, soluble Aβ spreads only as far as diffusion can carry it before it is removed. Where soluble Aβ diffuses into tissue that does not produce it, its concentration $m$ falls with distance from the source, because clearance, deposit growth and uptake by cells remove it along the way. The screening length $\ell_m$ is the distance over which $m$ falls by a factor of about $e$, to roughly 37% of its value at the starting point. Equation (15) gives $\ell_m$ when each loss is taken to be proportional to $m$, with the local values of $S$ and $v$.

$$\ell_m = \left(\frac{D_m}{\lambda_m + k_a\, S + k_u\, v}\right)^{1/2} \tag{15}$$

The losses in Eq. (15) are soluble clearance ($\lambda_m$), elongation onto accessible deposit material ($k_a\, S$) and uptake by unsaturated cells ($k_u\, v$). Omitting nonlinear losses changes this estimate by less than 10% in the reported regime. The length falls from 0.797 mm in clean tissue to 0.656 mm in the 4-week graft and 0.404 mm in its host. Soluble Aβ can therefore reach well into a graft of radius 0.45 mm. For a cell-borne aggregate, the relevant distance is the displacement scale $\ell_x$, how far its carrier moves during the mean cargo lifetime $\tau$ before degradation or release.

$$\ell_x = \left[2\, D_n\, \tau + (V\, \tau)^2\right]^{1/2}, \quad \tau = \frac{1}{k_d + k_r} \tag{16}$$

In Eq. (16), $2\, D_n\, \tau$ is the contribution of random motion and $(V\, \tau)^2$ that of drift at speed $V$, both over the mean cargo lifetime $\tau$. The displacement ratio $\Lambda$ compares how far a carrier moves its cargo, $\ell_x$, with how far soluble Aβ spreads before it is lost, $\ell_m$:

$$\Lambda = \frac{\ell_x}{\ell_m} \tag{17}$$

With the calibrated parameter values, the mean cargo lifetime is $\tau = 3.0$ days, giving $\ell_x = 0.304$ mm and $\Lambda = 0.46$. A value below one means that cargo is carried a shorter distance than soluble Aβ spreads. This estimate combines random motion with the peak unimpeded drift speed $V = 93$ µm $day^{-1}$. In the simulation, drift peaks near day 1.5, then falls to 49 µm $day^{-1}$ at 1 week and 18 µm $day^{-1}$ at 2 weeks. Equation (16) therefore overstates sustained drift and also omits the volume-filling reduction. Averaging squared displacement over an exponential lifetime at constant $V$ instead gives $\ell_x = 0.41$ mm and $\Lambda = 0.63$.

These estimates show that a cell carries its cargo a shorter distance than soluble Aβ spreads. Cells therefore do not take Aβ to places that soluble Aβ cannot reach. They do not need to. When a cell releases an aggregate in tissue that has no deposits, soluble Aβ can attach to the surface of that aggregate, and a deposit grows there. The question is then how much Aβ each of the two routes supplies. To answer it, we count what crosses the graft boundary by each route.

### 3.5 Accounting for delivery and for growth after arrival

Two properties of the equations explain the proposed mechanism. First, the graft mass balance separates delivery from internal redistribution. Let $M_g = \int_{\text{graft}} (m + F + b)\, \mathrm{d}V$ denote total graft Aβ. Two fluxes carry Aβ across the graft boundary. The first, $J_m = -D_m\, \partial m/\partial r$, is the flux of soluble Aβ: the amount that diffusion carries across a unit area of the boundary per unit time. The second, $J_b$, given by Eq. (8), is the flux of cargo: the amount of Aβ that migrating microglia carry across a unit area per unit time. We evaluate both radial fluxes at $r = R_g$ and take outward flux as positive. Multiplying each by the area of the graft surface, $4\pi R_g^2$, and reversing the sign gives the rates at which Aβ enters the graft by the two routes, $Q_m = -4\pi R_g^2 J_m$ and $Q_b = -4\pi R_g^2 J_b$. Adding Eqs. (1), (7) and (10) and integrating gives

$$\frac{\mathrm{d}M_g}{\mathrm{d}t} = Q_m + Q_b - \int_{\text{graft}} (\lambda_m\, m + k_d\, b)\, \mathrm{d}V \tag{18}$$

An Aβ molecule that enters inside a cell and is subsequently released has crossed the boundary only once. Uptake, release and aggregation within the graft cancel from Eq. (18). The integral on the right-hand side accounts for soluble clearance and intracellular degradation there. Integrating the entry rates $Q_m$ and $Q_b$ over time therefore assigns cumulative net entry to the two routes. After entry, molecules can change pools, so the calculation cannot assign a route of origin to each molecule in a final plaque.

The second property concerns the first aggregate at one point in the graft. In empty tissue, $F$ and hence $S$ are zero. However high the soluble concentration, elongation, surface-catalyzed growth and fibrillar uptake all vanish there. Insoluble cargo release or homogeneous nucleation must first supply material. The equations allow either source to do so.

Once this first material is present, a small deposit can grow many times larger by collecting soluble Aβ. To estimate this growth, recall that $F$ is the deposited Aβ per unit tissue volume and that $S$ is the part of $F$ accessible to growth and to uptake by microglia [Eq. (3)]. While deposits are small, with mean mass $F/c$ much less than the compaction mass $m_c$, all of their material is accessible and $S \approx F$. We also assume that each microglial cell carries much less Aβ than its capacity, $\beta$ much smaller than $\beta_{\text{max}}$. The factor $\Psi$ of Eq. (9), which reduces uptake as a cell fills, is then close to 1, and uptake from deposits becomes $U_F \approx \varphi\, k_p\, v\, F$. Equation (10) then becomes $\partial F/\partial t \approx \gamma(t)\, F + I(t)$. Here $\gamma = k_a\, m + k_2\, m^2 - \varphi\, k_p\, v$ is the net growth rate per unit of deposited mass: growth by addition of soluble Aβ minus removal by microglial uptake. The term $I = (1 - \rho)\, k_r\, b + k_1\, m^2$ is the rate at which cargo release and homogeneous nucleation supply new deposited material. In an initially deposit-free graft, $F(0) = 0$. The deposited mass $F$ at time $t$ is

$$F(t) \approx \int_0^t I(u) \exp\left[\int_u^t \gamma(w)\, \mathrm{d}w\right] \mathrm{d}u \tag{19}$$

Equation (19) gives each increment of initiating material $I$ a weight determined by the growth or loss it experiences after arrival. An early, small release can therefore contribute appreciably to the final mass wherever net growth stays positive. The approximation treats soluble Aβ, cargo and cell density as prescribed and applies to small deposits. The simulations solve for their subsequent interaction. Equation (19) gives deposited mass, whereas the experiments measured stained area, and the two are not proportional. Under Eq. (14), the stained area also depends on how many deposits share the mass: many small deposits and fewer large ones can occupy the same stained area.

### 3.6 A laser lesion isolates the short-term recruitment response

In the laser experiment of d’Errico et al. [1] (their Fig. 3), Aβ-containing microglia were followed for 24 h as they approached a focal laser injury in the cortex of living 5xFAD mice. To model that setting, we use a disc of radius 0.30 mm with 300 radial grid cells and zero flux at its edge (Fig. 2). The equations of §3.2 apply with one change: because the domain is a disc and not a sphere, the factors $r^2$ and $1/r^2$ in Eqs. (1), (4), (7) and (12) are replaced by $r$ and $1/r$. The injury source is $Q_{0,\mathrm{les}} \exp[-(r/w)^2] \exp(-t/\tau_s)$. We assume a width $w$ of 20 µm, a source duration characterized by $\tau_s = 0.25$ days and a signal-decay rate of 2.0 $\mathrm{day}^{-1}$. Deposits occupy 3.5% of the surrounding tissue area. A circle of radius 84.6 µm gives the same area as the 150 µm × 150 µm imaging window.

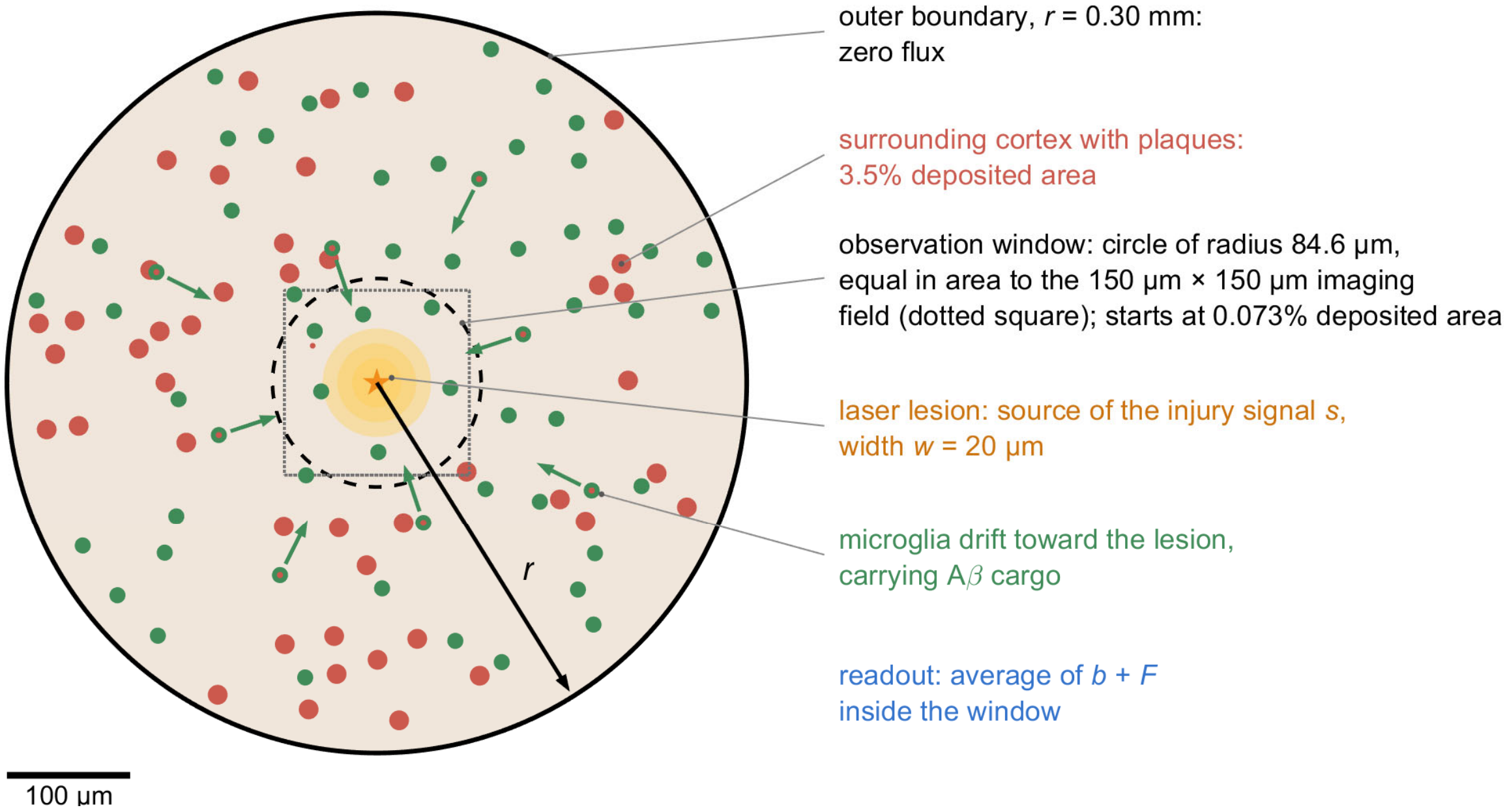

**Figure 2.** Geometry of the laser-lesion simulation, seen in the plane of the cortex. The domain is a disc of radius 0.30 mm with zero flux at its edge; $r$ is the radial coordinate, and the radius is divided into 300 grid cells. The lesion at the center is the source of the injury signal $s$, with width $w$ = 20 µm. The observation window is a circle of radius 84.6 µm, equal in area to the 150 µm × 150 µm imaging field (dotted square). Deposits initially occupy 0.073% of the window area and 3.5% of the surrounding cortical area. Microglia drift toward the lesion and carry Aβ cargo into the window. The model quantity compared with the measured Aβ signal is $b + F$, the Aβ inside microglia plus the Aβ in deposits, averaged over the window. Both are counted because the stain used in the experiment labels both, and the average is taken over the window because Aβ was measured only inside the imaging field. The disc, the window, the lesion width and the plaque coverage are drawn to scale; fewer microglia are shown than the model contains.

The experiment compared control mice with $\mathrm{Irf8}^{-/-}$ mice, and we simulate both. In both simulations, deposits initially occupy 0.073% of the window area. We estimated this value for control mice from group means (§7.2). The same calculation for $\mathrm{Irf8}^{-/-}$ mice gives 0.007%, a particularly uncertain estimate. We use 0.073% for both and test this choice in §7.2. The initial microglial density in $\mathrm{Irf8}^{-/-}$ mice is 0.825 of that in control mice. In the 24 h after injury, the number of microglia in the window rose 1.82-fold in control mice and 1.18-fold in $\mathrm{Irf8}^{-/-}$ mice. We fit $Q_{0,\mathrm{les}}$ so that the control simulation reproduces the first increase. In the $\mathrm{Irf8}^{-/-}$ simulation, we fit a multiplier on $\chi_s$ to the second increase. The fitted multiplier is 0.19.

The lesion experiment uses Thiazine Red, which labels aggregated Aβ carried by microglia as well as extracellular deposits. We therefore compare the measured fold change with the fold change in average $b + F$ inside the window. This choice assumes proportionality between stained area and the combined cargo and deposit mass. The graft comparison uses its own 6E10 observation rule, Eq. (14).

### 3.7 Numerical method

We discretize the equations by a conservative finite-volume method on a uniform radial grid. Diffusive fluxes use second-order centered differences. Chemotactic fluxes use upwinding: the flux across each grid-cell face is computed from the density on the side that the microglia are leaving, and it includes the volume-filling factor $1 - v/v_{\max}$ of Eq. (5). A true density cannot be negative, but when drift dominates random motion, a centered formula for the drift can give computed densities that oscillate from one grid cell to the next and fall below zero. Upwinding is used to avoid this numerical error. Cells and cargo use the same discrete transport operator, preserving a spatially uniform cargo-to-cell ratio during transport alone.

The graft calculation contains $6 \times 400$ ordinary differential equations and has a grid-cell face exactly at the graft boundary. A variable-order backward differentiation formula (BDF) integrator solves this stiff system using a supplied Jacobian sparsity pattern, a relative tolerance of $10^{-6}$ and an absolute tolerance of $10^{-9}$. Refining the grid from 200 to 800 grid cells changes graft load by 0.3% at 4 weeks and 0.1% at 16 weeks (Fig. S2). All fields remain nonnegative in the reported checks. The implementation uses base MATLAB without toolboxes; a baseline run takes about 1.7 s.

Boundary-flux integrals require finer time resolution than weekly output provides. The initial soluble influx is large and brief, so we integrate Eq. (18) using three Gauss–Legendre nodes within each integrator step. Onset times in §5.5 are evaluated on a 0.02-day grid.

## 4 Which measurements constrain the model?

How much Aβ have microglia carried into a graft by the time we examine it? A tissue section shows the cells present that day and the area occupied by visible deposits. Cells that entered earlier may already have released their cargo, and the deposits they started may have continued to grow. We therefore use cell counts at two time points to reconstruct recruitment, then use amyloid measurements to estimate how often released cargo starts a deposit and how fast deposits grow. To fit a parameter, we adjust it until the model reproduces the measured value. Table 2 pairs each fitted parameter with the measurement used to fit it. Table 3 lists the inputs held fixed during calibration, and Table 4 summarizes how each experiment is used.

### 4.1 What do the two cell counts tell us about recruitment?

In control grafts, microglial density falls from $751 \pm 84$ cells $mm^{-2}$ at 2 weeks to $517 \pm 32$ cells $mm^{-2}$ at 4 weeks. In the model, the injection injury draws host microglia into the graft. As the injury signal fades, the population settles toward the density the graft can sustain.

We use the 2-week count to fit the chemotactic sensitivity $\chi_s$. For a given gradient of the injury signal, a larger $\chi_s$ makes cells move faster toward the injury [Eq. (6)]. We use the 4-week count to fit the graft carrying capacity relative to the host, $f_{v,\text{graft}}$ [Eq. (4)]. The fitted value of 0.271 means that the graft can sustain about 27% of the host reference density. At 4 weeks, the density is still above this long-term level. The inflow of cells weakens as the injury signal fades, but the excess cells already in the graft are lost only gradually, over a time of about $1/g_n = 20$ days.

The laser lesion lets us examine recruitment over hours (§3.6). In the 24 h after injury, the number of microglia in the imaging window rose 1.82-fold in controls and 1.18-fold in Irf8-deficient mice. We use the control response to fit $Q_{0,\text{les}}$, the peak rate at which the lesion produces the attracting signal. Matching the smaller response in deficient mice requires multiplying $\chi_s$ by 0.19 in the lesion simulation. We then predict the change in Aβ inside the window by adding the cargo in microglia to the Aβ in deposits. The 6-h cell counts and the Aβ measurements provide separate comparisons (§5.3).

**Table 2.** Measurements used to calibrate the model. Five parameters describe the graft and host. A sixth sets the strength of the laser lesion signal, with one additional fit for the $Irf8^{-/-}$ response. For aged recipients, we use the ratio of intracellular Aβ cluster counts after 24 h in culture ($\varphi_{\text{aged}} = 0.494$) as a proxy for fibrillar uptake relative to control [Eq. (9)]. This value is not fitted.

| Symbol | Physical meaning | Value | Measurement and use |
| --- | --- | --- | --- |
| **Aβ deposition in the graft and uptake by microglia** | | | |
| $k_a$ | Rate of soluble Aβ attachment to existing deposits, Eq. (2) | 0.2845 $\text{day}^{-1}$ | Microdialysis in plaque-bearing mice [18, 19] motivates the target. We fit $k_a$ so that at 4 weeks mean soluble Aβ in the host is 80% below the deposit-free level ($m = 1$). |
| $c_F$ | Deposited Aβ mass per percentage point of stained area (§3.1) | 34.76 units per 1% area | We fit $c_F$ to the 0.586% area stained in control grafts at 4 weeks (Fig. 2h of d’Errico et al. [1]). It also converts the initial host burden to mass (Table 3). |
| $m_{\text{seed}}$ | Insoluble Aβ released per new deposit, Eq. (11) | $4.65 \times 10^{-4}$ units per deposit | We fit $m_{\text{seed}}$ to the BLZ945 graft load ratio of 0.256 (Extended Data Fig. 7f,g). It includes unsuccessful releases, so cluster counts alone cannot determine it. Larger values yield fewer deposits and raise the assumed half-visibility mass, $\mu_{\text{det}} = 10\ m_{\text{seed}}$ [Eq. (14), Table 3]. |
| $\varphi_{\text{aged}}$ | Fibrillar Aβ uptake in aged recipients relative to controls, Eq. (9) | 0.494 (proxy) | The aged-to-adult cluster ratio after 24 h in culture (Extended Data Fig. 4d) serves as a proxy. The assay and the graft study differed in age, sex composition and setting. Floden and Combs [20] support lower uptake with age. This supports a value below one, but not the specific value 0.494. |
| **Recruitment after laser injury and graft implantation** | | | |
| $Q_{0,\text{les}}$ | Peak production rate of the injury signal $s$ at the center of the laser lesion immediately after injury (§3.6) | 107.1 $\text{day}^{-1}$ | The control microglial count rose 1.82-fold in the imaging window over 24 h (Fig. 3e of d’Errico et al. [1]). |
| Factor on $\chi_s$ | Chemotactic sensitivity in the $Irf8^{-/-}$ laser lesion relative to control (§3.6) | 0.19 | The $Irf8^{-/-}$ count rose 1.18-fold in 24 h (Fig. 3e of d’Errico et al. [1]). We apply this additional fit only to the lesion. |
| $\chi_s$ | Microglial drift speed per unit gradient of the injury signal, Eq. (6) | 0.0855 $\text{mm}^2\ \text{day}^{-1}$ per unit $s$ | The early influx brought the control graft density to 751 microglia $\text{mm}^{-2}$ at 2 weeks (Fig. 1d of d’Errico et al. [1]). |

| Symbol | Physical meaning | Value | Measurement and use |
| --- | --- | --- | --- |
| $f_{v,\mathrm{graft}}$ | Microglial carrying capacity in the graft relative to the host, Eq. (4) | 0.271 | We fit the long-term capacity to the fall in graft density from 751 microglia $mm^{-2}$ at 2 weeks to 517 microglia $mm^{-2}$ at 4 weeks (Fig. 1d of d’Errico et al. [1]). The same study found no prominent cell death among graft microglia (their Fig. 1e,f; TUNEL staining, which marks dying cells). This suggests that cells left the graft, but the study did not follow where they went. In the model, cells in excess of the graft capacity are removed by the logistic term of Eq. (4), which does not distinguish cell death from departure. |

## 4.2 How do amyloid measurements distinguish growth from seeding?

We use individual measurements from the published Source Data of d’Errico et al. [1] for six of the seven fits in Table 2. The remaining fit draws on microdialysis measurements of soluble Aβ in brain interstitial fluid [18, 19]. These measurements help us estimate how rapidly existing deposits draw Aβ out of solution.

**Growth of existing deposits.** Soluble Aβ attaches to accessible fibril surfaces at a rate governed by the elongation coefficient $k_a$ [Eq. (2)]. Increasing $k_a$ transfers more Aβ into deposits and leaves less in solution. We adjust $k_a$ until the mean soluble concentration in the host at 4 weeks is 80% below the deposit-free reference level. This gives $k_a = 0.2845$ $\mathrm{day}^{-1}$.

**Stained area.** The graft experiments report the fraction of a section occupied by visible deposits. The source study consists of several experiments, each carried out on its own group of mice with its own controls. We call each such group a cohort. Even among controls examined at 4 weeks, that fraction varied nearly fourfold across cohorts. It was 0.586 ± 0.093% in the Irf8 cohort (source Fig. 2h), 1.083 ± 0.231% in Extended Data Fig. 4j and 0.274 ± 0.067% in Extended Data Fig. 7g. We therefore compare each perturbation with its own cohort’s control.

Matching the 4-week control value of 0.586% gives a conversion factor of $c_F = 34.76$ model units of deposited Aβ per percentage point of stained area. This conversion also determines how much deposited Aβ the host contains at transplantation, because we assume an initial host burden of 0.20% stained area. The observation rule in Eq. (14) then accounts for how that material is distributed among deposits and how much of each deposit is visible.

**Initiation of new deposits.** At 4 weeks, grafts in BLZ945-treated mice had 13.2% of the microglial density and 25.6% of the stained area of vehicle-treated controls. We impose the measured reduction in cell density and fit $m_{\mathrm{seed}}$ to the ratio of stained areas. This parameter gives the average amount of insoluble Aβ released per deposit started when few sites are occupied [Eq. (11)]. It includes material that fails to start a deposit. For a given amount released, a larger $m_{\mathrm{seed}}$ therefore yields fewer deposits. It also raises the mass needed for detection because we assume that a deposit becomes half visible at ten times $m_{\mathrm{seed}}$ (§3.3).

The precision of each comparison depends on how many mice contributed the measurements. For example, source Fig. 2h contains 14 grafts from 7 control mice and 12 grafts from 6 $Irf8^{-/-}$ mice. Grafts from the same mouse may resemble one another. For two grafts per mouse with equal variances and nonnegative correlation, the standard error can be 1 to $\sqrt{2}$ times the reported graft-level value. Other panels have unequal numbers of grafts per mouse, and the isolated-cell assay includes many cells from each mouse (Extended Data Fig. 4d). The source data do not identify which grafts came from which mouse, so we cannot recalculate standard errors at the mouse level. We therefore use the reported means and standard errors. When we say below that a model value lies within one reported standard error of a measurement, we mean only that it falls inside the reported error bar. This describes how close the two numbers are; it is not a statistical test of the model, because the true uncertainty may be larger than the reported one.

## 4.3 Which measurements determine the range of each transport route?

To start or enlarge a deposit inside the graft, Aβ must first reach it. Two measurements determine the distance over which soluble Aβ spreads in tissue free of deposits and cellular uptake. The diffusivity $D_m$, 62.3 $\mu m^2\ s^{-1}$ [21], describes how rapidly Aβ spreads. The clearance rate $\lambda_m$, $9.8 \times 10^{-5}\ s^{-1}$ [18], gives a half-life of 1.97 h. Together they give a screening length of 0.797 mm, the distance over which the concentration falls to about 37% of its starting value. Uptake by cells and growth of deposits shorten this distance to 0.656 mm in the 4-week graft (§3.4). This still exceeds the graft radius of 0.45 mm.

For intracellular Aβ, the relevant distance is how far a cell moves before it degrades or releases its cargo. We estimate the random-motility coefficient $D_n$ to be $2.25 \times 10^{-3}\ mm^2\ day^{-1}$ on the basis of the roughly 2 weeks it takes microglia to populate the graft. This is an order-of-magnitude estimate. The fitted response to injury adds directed movement. With the assumed degradation and release rates, the mean cargo lifetime is 3.0 days. Combining random motion with the peak drift speed gives a displacement scale of 0.304 mm (§3.4). Even at this speed, the estimated distance is less than half the distance over which soluble Aβ spreads in the graft.

The supply of cargo near the graft boundary also depends on how many plaques a cell encounters in the host. To estimate how many plaques are available per unit volume, we start with the cortical count of 38.6 ± 5.7 plaques $mm^{-2}$ (source Extended Data Fig. 6b). A section of thickness $T$ shows every plaque that it cuts, including plaques whose centers lie outside it. A plaque of diameter $d$ is cut if its center lies within a layer of thickness $T + d$: inside the section, or less than $d/2$ beyond either face. The count per unit area is therefore the number of plaques per unit volume multiplied by $T + d$. Dividing the count by $T + d$, a conversion known as the Abercrombie correction [22], gives the number per unit volume. With $T = 25$ µm and an assumed plaque diameter $d = 20$ µm, the initial host density is 857 deposits $mm^{-3}$.

**Table 3.** Inputs held fixed during calibration. The last column gives the source of each measurement, the calculation used to derive an input or the basis for an assumption. Table S1 shows how halving or doubling each assumed input affects the 4-week control graft load and the $Irf8^{-/-}$ load relative to control.

| Symbol | Physical meaning | Value | Basis for the value and effect on graft load |
| --- | --- | --- | --- |
| **Soluble Aβ supply, spread and clearance** | | | |
| $D_m$ | Diffusivity of soluble Aβ, Eq. (1) | 5.383 $mm^2\ day^{-1}$ | **Measured.** The diffusivity is 62.3 $\mu m^2\ s^{-1}$ [21] before conversion to $mm^2\ day^{-1}$. |
| $\lambda_m$ | Clearance rate of soluble Aβ, Eq. (1) | 8.467 $day^{-1}$ | **Measured.** The clearance rate is $9.8 \times 10^{-5}\ s^{-1}$ [18] before conversion to $day^{-1}$. |

| Symbol | Physical meaning | Value | Basis for the value and effect on graft load |
| --- | --- | --- | --- |
| $q_0$ | Production rate of soluble Aβ in the host, Eq. (1) | 8.467 $day^{-1}$ | **Normalization.** We express the soluble Aβ concentration $m$ as a multiple of a reference concentration: the level reached in host tissue without deposits or uptake by cells (§3.1). In such tissue, production $q_0$ balances clearance $\lambda_m m$ when $m = q_0/\lambda_m$. Setting $q_0$ equal to $\lambda_m$ therefore gives $m = 1$ at the reference concentration; $m = 0.4$, for example, means 40% of it. |
| $\rho$ | Fraction of released cargo that enters solution, Eq. (1) | 0.10 | **Assumed.** Cultured microglia release fibrillar Aβ slowly and largely undegraded [23, 24]. The soluble fraction is unknown. Halving or doubling $\rho$ changes the 4-week graft load by at most 7% (Table S1). |
| **Microglial movement and crowding** | | | |
| $D_n$ | Random motility of microglia, Eq. (5) | $2.25 \times 10^{-3}$ $mm^2$ $day^{-1}$ | **Estimated.** We infer the order of magnitude of $D_n$ from the 2 weeks needed to populate the graft. This is a population estimate. |
| $\nu_{max}$ | Maximum microglial density relative to the homeostatic density, Eqs. (5) and (8) | 4.0 | **Assumed.** The ceiling exceeds the baseline peak of 1.35 and the threefold rise in neocortical density in plaque-bearing mice [25]. Halving or doubling it changes the 4-week graft load by at most 10% (Table S1). |
| **Formation and growth of deposits** | | | |
| $k_2$ | Secondary nucleation on existing aggregates, Eq. (2) | 0.50 $day^{-1}$ | **Assumed.** Meisl et al. [2] support surface-catalyzed nucleation of Aβ42. We choose a rate of the same order as the fitted elongation rate $k_a$. Halving or doubling $k_2$ changes the 4-week graft load by less than 2% (Table S1). |
| $m_c$ | Mass at which a loose deposit becomes compact, Eq. (3) | 0.583 units per deposit | **Assumed.** Mean deposit mass is lower both in the host at transplantation (0.008 units) and in the graft at 16 weeks (0.26 units). Halving or doubling $m_c$ changes the 4-week graft load by about 1% (Table S1). |
| $k_1$ | Formation of new aggregates directly from solution, Eqs. (1), (10) and (11) | $10^{-8}$ $day^{-1}$ | **Assumed.** At $m = 1$, $k_1$ gives the normalized deposited concentration formed per day without carriers. The rate in tissue at interstitial Aβ levels is unknown. Section 5.1 gives the rate needed to change the conclusion. |
| **Uptake, storage, degradation and release of Aβ** | | | |
| $k_d$, $k_r$ | Lysosomal degradation ($k_d$) and release ($k_r$) of intracellular Aβ, Eq. (7) | 0.03, 0.30 $day^{-1}$ | **Assumed.** d’Errico et al. [1] did not measure these rates. Cultured microglia degrade about 20% of fibrillar cargo in 2–3 days and retain over 80% at 3 days [24] and 40% at 12 days [23]. The implied loss rate (about 0.08 $day^{-1}$) is closer to $k_d$ than to the faster release rate. Table S1 and Supplement S3 examine slower release. |
| $k_p$, $k_u$ | Uptake of deposited Aβ ($k_p$) and soluble Aβ ($k_u$), Eq. (9) | 0.040, 0.10 $day^{-1}$ | **Assumed.** $k_u$ is about 1.2% of $\lambda_m$. Depletion studies [26, 27] provide qualitative context for both rates, not direct estimates. Graft load is particularly sensitive to $k_p$. Host plaque counts alone cannot bound changes in stained area. |

| Symbol | Physical meaning | Value | Basis for the value and effect on graft load |
| --- | --- | --- | --- |
| $\beta_{\max}$ | Maximum intracellular cargo per unit microglial density, Eq. (9) | 30 model units of Aβ per unit $v$ | **Assumed.** At $v = 1$, cells can hold 30 times the reference soluble concentration (§3.1). At $3.2 \times 10^{4}$ cells $mm^{-3}$, this gives $9.4 \times 10^{-4}$ units per cell, about twice the fitted $m_{\text{seed}}$ (Table 2). Peak baseline cargo reaches 0.58 of capacity. Halving or doubling $\beta_{\max}$ changes the 4-week graft load by about 3% (Table S1). |
| $\varphi$ | Uptake of deposited (fibrillar) Aβ by microglia, relative to control cells; a factor in $U_F$, the rate of this uptake in Eq. (9) | 1 (control) | **Reference value.** Values below 1 reduce uptake. We use 0.494 for aged recipients (Table 2) and 0 to disable fibrillar uptake in the $Cx3cr1^{-/-}$ simulation (§7.2). |
| **Graft and host dimensions** | | | |
| $R_g$ | Graft radius | 0.45 mm | **Estimated.** Histological sections give the graft radius. For comparison, a sphere containing the injected volume of 3 µL would have a radius of 0.89 mm. |
| $R_{\text{out}}$ | Radius of the outer host boundary, where flux is zero | 2.50 mm | **Domain choice.** The boundary lies 2.05 mm beyond the graft edge, about 2.6 screening lengths $\ell_m$ in deposit-free tissue. |
| **Microglial density and recovery** | | | |
| $v_0$ | Homeostatic density of host microglia, the reference for $v$ | 1 ($3.2 \times 10^{4}$ cells $mm^{-3}$) | **Reference value.** In the baseline $Irf8^{-/-}$ and BLZ945 runs, we apply the measured graft cell density ratios (0.133 and 0.132, respectively) to host and graft. BLZ945 also reduced cortical density by about 80% (Extended Data Fig. 7). The $Irf8^{-/-}$ host reduction is assumed (§4.4 and Table S2). |
| $g_n$ | Rate at which cell density approaches the local carrying capacity $K_v$, Eq. (4) | 0.05 $day^{-1}$ | **Assumed.** The rate corresponds to 20 days. After drug-induced depletion, cells repopulate tissue in 1–2 weeks. An excess can take 2 months to resolve [28, 29]. Halving or doubling $g_n$ changes the 4-week graft load by about 2% (Table S1). |
| **Deposit visibility and initiation of new sites** | | | |
| $\mu_{\text{det}}$ / $m_{\text{seed}}$ | Mass at half visibility ($\psi = 0.5$) relative to the mass released per new deposit, Eq. (14) | 10 | **Assumed.** A deposit of mass $m_{\text{seed}}$ is barely visible ($\psi \approx 0.001$). It must grow tenfold to reach half visibility. For a section of thickness $T = 25$ µm, this gives a modeled diameter of about 8 µm (§§3.3 and 7.1). We define local onset separately at 0.05% stained area. |
| $\sigma$ | New sites per unit mass from nucleation in solution relative to cargo release, Eq. (11) | $10^{3}$ | **Assumed.** A nucleus contains a few monomers and a released cluster contains many thousands. This difference motivates the order of magnitude. Halving or doubling $\sigma$ leaves the reported results unchanged (Table S1). |
| $c_{\text{sat}}$ | Site density at which released Aβ can only enlarge existing deposits, Eq. (11) | $c_h$ | **Assumed.** We set $c_{\text{sat}}$ equal to the initial host deposit density. This makes it 20 times higher in aged recipients and strongly affects their predicted graft load (§5.4). |
| $\kappa$ | Conversion of projected deposit area to percent stained area, Eq. (14) | $6.87 \times 10^{-3}$ | **Derived.** We choose $\kappa$ once so that Eq. (14) reproduces the assumed 0.20% stained area at the initial host deposit density $c_h$. |

| Symbol | Physical meaning | Value | Basis for the value and effect on graft load |
|---|---|---|---|
| **Injury signal after graft implantation** | | | |
| $D_s$, $\lambda_s$ | Diffusivity ($D_s$) and decay rate ($\lambda_s$) of the injury signal, Eq. (12) | 0.05 $mm^2$ $day^{-1}$, 0.30 $day^{-1}$ | **Assumed.** The signal range $\sqrt{(D_s/\lambda_s)}$ is 0.41 mm, close to $R_g$. In rat cortex, cell division occurs within 0.3 mm of a stab wound. Microglia and macrophages account for about 40% of dividing cells [30]. With $\chi_s$ fixed at its fitted value, halving or doubling either input changes the 4-week graft load by up to 15% (Table S1). |
| $Q_0$, $\tau_s$ | Initial strength ($Q_0$) and decay time ($\tau_s$) of the signal source inside the graft after injection, Eq. (12) | 0.60 $day^{-1}$, 7.0 days | **Assumed.** $Q_0$ sets the scale of $s$ used to fit $\chi_s$. The laser lesion has a separate $Q_{0,\text{les}}$ (Table 2) and a decay time of 0.25 days. After a cortical stab wound, microglial proliferation in mice peaks at 3 days and ends by day 5 [31]. In rats, cell division continues beyond 7 days and largely ends by day 14 [30]. Graft cell density falls from 2 to 4 weeks [1]. Halving or doubling $\tau_s$ changes the 4-week graft load by −15% and +18%, respectively (Table S1). |
| **Host tissue at transplantation** | | | |
| $F_h$ | Initial deposited Aβ in the host, Eq. (13) | 0.20% of area in young mice, 4.0% in aged mice | **Assumed.** We convert stained area to mass using $c_F$ (Table 2). Bader et al. [32] report cortical staining of 0.014% at 2 months and 0.08% at 3 months in 5xFAD mice. Grathwohl et al. [26] report about 2% at 3–4 months in APPPS1 mice (§7.3). Halving or doubling $F_h$ changes the 4-week graft load by −23% and +32% and the $Irf8^{-/-}$ load ratio to 0.33 and 0.14, respectively (Table S1). Section 5.4 examines the aged case. |
| $m_h$, $b_h$ | Initial soluble Aβ ($m_h$) and intracellular cargo ($b_h$) in the host, Eq. (13) | 0.4 for $m_h$, computed $b_h$ | **Assumed and derived.** In J20 mice, interstitial Aβ42 falls by 80% as plaques accumulate [19]. We assume an intermediate $m_h$ of 0.4 relative to deposit-free tissue. Soluble Aβ adjusts at rate $\lambda_m$, so halving or doubling $m_h$ changes the 4-week graft load by less than 2% (Table S1). We calculate $b_h$ by balancing uptake at $m_h$ and $F_h$ against degradation and release. |
| $c_h$ | Initial number of host deposits per unit volume, Eq. (13) | 857 $mm^{-3}$ | **Derived.** The cortical count was 38.6 ± 5.7 plaques $mm^{-2}$ (Extended Data Fig. 6b of d’Errico et al. [1]). The Abercrombie correction [22] uses a 25 µm section and an assumed plaque diameter of 20 µm. The $Irf8^{-/-}$ count was similar at 41.2 ± 5.9 plaques $mm^{-2}$. |

## 4.4 What can we predict from a graft cell count?

The $Irf8^{-/-}$ grafts provide a way to ask whether fewer microglia alone can explain the reduction in amyloid burden. We use the measured 4-week cell density, 0.133 of control, and reserve the graft amyloid load for comparison with the prediction. In the baseline calculation, we reduce the reference density to the same fraction in the host and graft. This isolates the effect of cell abundance. In host cortex, d’Errico et al. [1] also found fewer microglia associated with plaques and less Aβ per cell. We examine those changes separately.

A low count at 4 weeks could mean that few cells entered or that many entered, delivered cargo and left. Horiuchi et al. [33] found largely normal microglial colonization of the Irf8-deficient brain. We therefore also consider hosts with more cells available to enter the graft.

We repeat the calculation with host densities of 0.355, 0.825 and 1.0 times control (Table S2). The first value uses the relative number of microglia per cortical plaque as a proxy (Extended Data Fig. 6f). The second uses the cortical cell count before laser injury (§3.6). The third retains the control host density. In each case, we reproduce the same low graft density by reducing cell motility or by lowering graft carrying capacity with normal or weakened chemotaxis. Further simulations reduce host cargo per cell to 0.663 of control, the measured ratio (§5.4).

In the model, cargo moves with the cell body. The fitted peak drift speed in controls is 93 µm $day^{-1}$, or 3.9 µm $h^{-1}$. Nimmerjahn et al. [34] observed cell bodies moving at 1–2 µm $h^{-1}$ in a small subset of microglia. Davalos et al. [35] observed processes extending toward an acute injury while cell bodies stayed in place. These experiments differ from long-term graft colonization. They raise uncertainty about the fitted drift but do not establish an upper bound for injury-associated movement of cell bodies. Tracking labeled cargo in grafts could reveal whether cells also pass Aβ to neighbors or release it from the tips of their processes. Neither process is included in the model or constrained by measurements.

How much directed movement is needed to explain the early influx? With random motion alone, the modeled density rises from 415 cells $mm^{-2}$ at 2 weeks to 442 cells $mm^{-2}$ at 4 weeks. Migration toward the injury produces the observed early peak and subsequent decline from 751 to 517 cells $mm^{-2}$. How strongly cells move toward the injury depends on the chemotactic sensitivity $\chi_s$, which converts the gradient of the injury signal into a drift speed [Eq. (6)]. Halving $\chi_s$ halves that speed: the peak drift falls from 3.9 to 1.9 µm $h^{-1}$, and the 2-week density falls from 751 to 621 cells $mm^{-2}$. At one-quarter of the fitted $\chi_s$, that density falls to 530 cells $mm^{-2}$.

Later delivery leaves less time for deposits to grow. Halving $\chi_s$ reduces the predicted stained area at 4 weeks from 0.59% to 0.48% (Fig. S3). In this calculation, we changed only $\chi_s$. We held all other parameters at their baseline values without refitting.

In aged and Cx3cr1-deficient recipients, grafts contain nearly as many microglia as control grafts yet show less staining. These comparisons let us explore how uptake and degradation per cell affect deposition (§5.4).

**Table 4.** Which measurements are used to fit the model parameters, and which test a prediction? BLZ945 treatment and Irf8 deficiency each left about 13% of the control microglial density. We used the BLZ945 load to fit seeding and withheld the $Irf8^{-/-}$ load to test the prediction. Their similar cell densities make it hard to distinguish mechanisms. Load is the percentage of tissue area stained for Aβ. Ratios are relative to each cohort’s control. Panel numbers refer to d’Errico et al. [1]. Table 2 gives the independent microdialysis data used to fit $k_a$.

| **Experiment** | **Measurements** [1] | **How we use the data** | **Why it matters** |
| --- | --- | --- | --- |
| **A. Which measurements are used to fit the parameters for microglial migration and Aβ deposition?** | | | |
| Control grafts, cell counts (Fig. 1d) | At 2 weeks, 751 ± 84 cells $mm^{-2}$. At 4 weeks, 517 ± 32 cells $mm^{-2}$. | Fit $\chi_s$ to the early count and $f_{v,\mathrm{graft}}$ to the later count. | The first count reflects recruitment. The second reflects retention. |

| **Experiment** | **Measurements** [1] | **How we use the data** | **Why it matters** |
| --- | --- | --- | --- |
| Control grafts, staining (Fig. 2h) | Aβ stained 0.586 ± 0.093% of the graft at 4 weeks. | Fit $c_F$ to the stained area. | This links deposited mass to visible stain. |
| BLZ945 treatment (Extended Data Fig. 7f,g) | At 4 weeks, cell density was 0.132 and load was 0.256 ± 0.083 relative to vehicle controls. | Set $v_0$ to 0.132 of control. Fit $m_{\text{seed}}$ to the load ratio. | The fit gives the average mass released per new deposit. |
| **B. Can fewer microglia explain the loss of staining at 4 weeks?** | | | |
| $Irf8^{-/-}$ mice (Fig. 2g,h) | Relative to controls, cell density was 0.133 and graft load was 0.244 ± 0.061. | Set $v_0$ to 0.133 of control in host and graft. Predict the load. | This isolates the effect of cell number. Table S2 explores other Irf8 effects. |
| **C. Why does staining fall when the 4-week microglial count stays close to control?** | | | |
| Aged mice, 8–11 months (Extended Data Fig. 4d,i,j) | Cell density was 1.08 and load was 0.177 ± 0.134 relative to young mice. | Use the aged-to-adult cluster ratio in isolated cells as an uptake proxy ($\varphi = 0.494$). Assume 4.0% initial host staining. | Both uptake and the supply of host deposits can affect delivery. |
| $Cx3cr1^{-/-}$ mice (Extended Data Fig. 5b,c) | Cell density was 0.98 and load was 0.273 of control. | Block fibrillar uptake ($\varphi = 0$) or fit a 24-fold increase in degradation ($k_d$). | Both changes reduce the cargo available for release. |
| **D. Does the model reproduce the time course in a separate cohort?** | | | |
| Separate graft cohort (Extended Data Fig. 1c) | Stained area was 0.198 ± 0.075% at 2 weeks, 1.083 ± 0.231% at 4 weeks and 1.924 ± 0.519% at 16 weeks. | Compare the time course without refitting the model (§5.4). | The 4-week value is almost twice the fitted 0.586%. |
| **E. Does Aβ accumulate as microglia move toward an injury?** | | | |
| Laser lesion at 24 h (Fig. 3c–e) | Cell counts rose 1.82-fold in $Irf8^{+/+}$ mice and 1.18-fold in $Irf8^{-/-}$ mice. Aβ rose 9.40-fold and 6.45-fold, respectively. | Fit $Q_{0,\text{les}}$ and the $Irf8^{-/-}$ multiplier on $\chi_s$ to cell counts. Predict the Aβ increase (§3.6). | The stain detects both cargo and deposits (§§5.3 and 7.2). |
| **F. Where do the carriers and their cargo come from?** | | | |
| Cortical plaques (Extended Data Fig. 6b) | Sections contained 38.6 ± 5.7 plaques $mm^{-2}$. | A 25 µm section and an assumed plaque diameter of 20 µm give $c_h = 857$ deposits $mm^{-3}$. | Host plaques supply cargo for uptake. |
| Cell origin (Extended Data Figs. 2e and 3a–c) | No graft microglia came from donors. Graft loads were similar in $Ccr2^{-/-}$ and $Ccr2^{+/-}$ mice despite differences in monocyte entry. | Exclude donor cells and blood monocytes as carriers. | Only host microglia carry Aβ in the model. |

Integrating each flux across the graft boundary gives the cumulative net amount of Aβ delivered by diffusion and by migrating cells. We next ask whether the route that supplies most of the Aβ also determines where visible deposits form.

# 5 Results

By 4 weeks, diffusion has supplied 89.5% of the net Aβ entering the modeled graft. Yet the smaller amount carried by microglia determines whether deposits become visible. To understand how, consider what happens at a single site. Soluble Aβ can reach that site before a deposit exists. An incoming cell can release an aggregate there, giving soluble Aβ a surface on which to accumulate. We first separate these two steps in the model, then follow their consequences from the graft rim to its center and compare them with the experiments.

## 5.1 Released cargo gives soluble Aβ a surface on which to accumulate

What happens if a microglial cell can enter the graft but cannot take up or release Aβ? We let cells migrate normally and set their soluble uptake, fibrillar uptake and release rates ($k_u$, $k_p$ and $k_r$) to zero. We call such cells inert carriers. Soluble Aβ still diffuses into the graft.

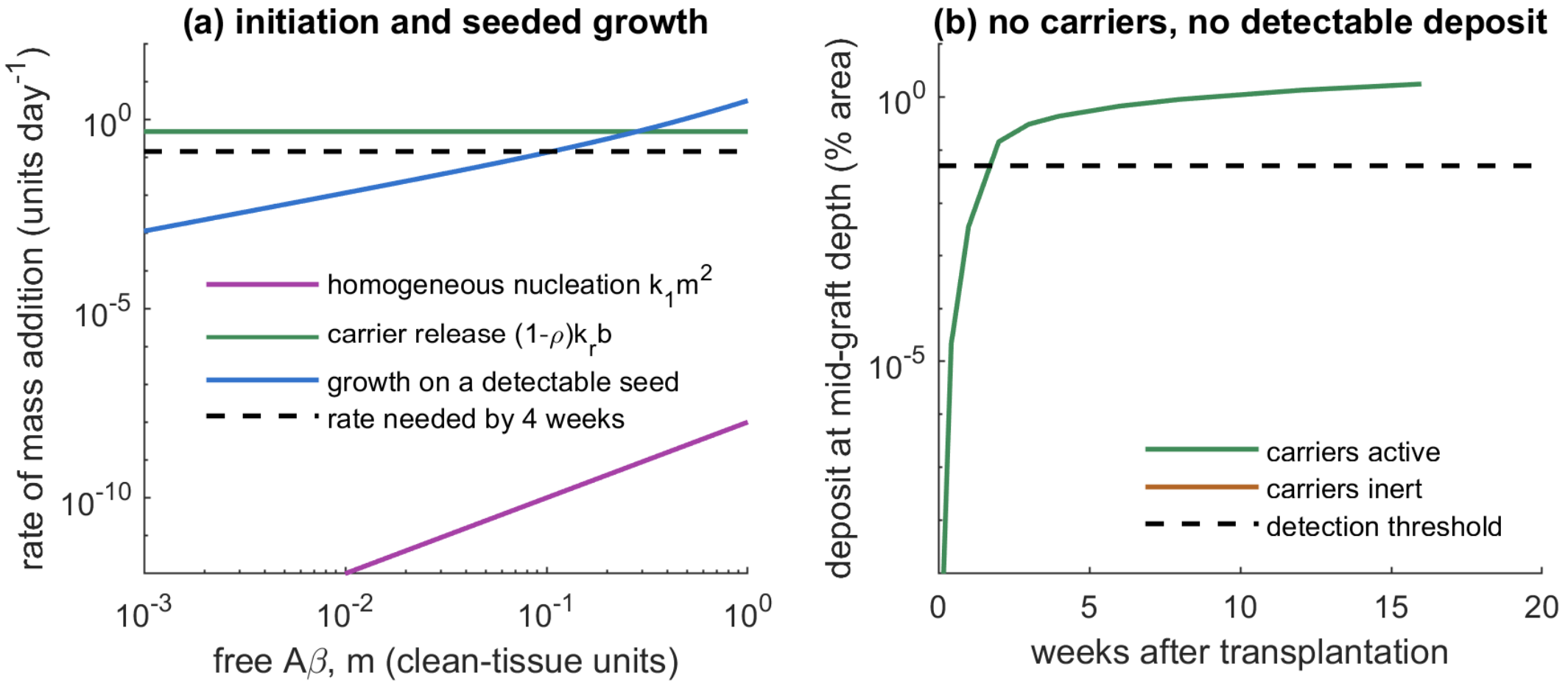

**Figure 3.** Initiation and growth in an initially deposit-free graft. (a) Rates of mass addition by insoluble cargo release, homogeneous nucleation and growth on an existing detectable seed, plotted against soluble Aβ concentration. The dashed line marks the rate needed to reach detection within 4 weeks. (b) Predicted stained area at mid-graft depth for active and inert carriers. The active-carrier curve crosses the detection threshold (dashed line). The inert-carrier curve lies below the plotted range.

With these inert carriers, the only way to form a first growth surface is for Aβ to aggregate directly from solution, a process called homogeneous nucleation. At the assumed nucleation rate ($k_1 = 10^{-8}$ $day^{-1}$), only $1.6 \times 10^{-11}\%$ of the graft area registers as stained after 16 weeks. With active carriers, which take up and release Aβ, the same growth law yields 2.397% stained area (Fig. 3). Release supplies the initial aggregate, and subsequent attachment of soluble Aβ enlarges it.

This conclusion depends on the rate of homogeneous nucleation. In runs with inert carriers, staining remains below detection for $k_1$ below approximately $10^{-3}$ $day^{-1}$. Near $k_1 = 5 \times 10^{-3}$ $day^{-1}$, the largest deposit reaches the mass at which half its projected area registers as stained. Rapid plaque appearance in APP-transgenic cortex [36] makes spontaneous initiation worth considering, although its rate in graft tissue is unknown. At the baseline rate, the location and timing of cargo arrival therefore matter.

## 5.2 Deposits grow first near the rim, where cargo arrives earliest

The injury draws host microglia across the graft boundary. At a given depth, cargo appears before deposited mass rises (Fig. 4). Sites near the rim receive cargo first and have longer to accumulate Aβ.

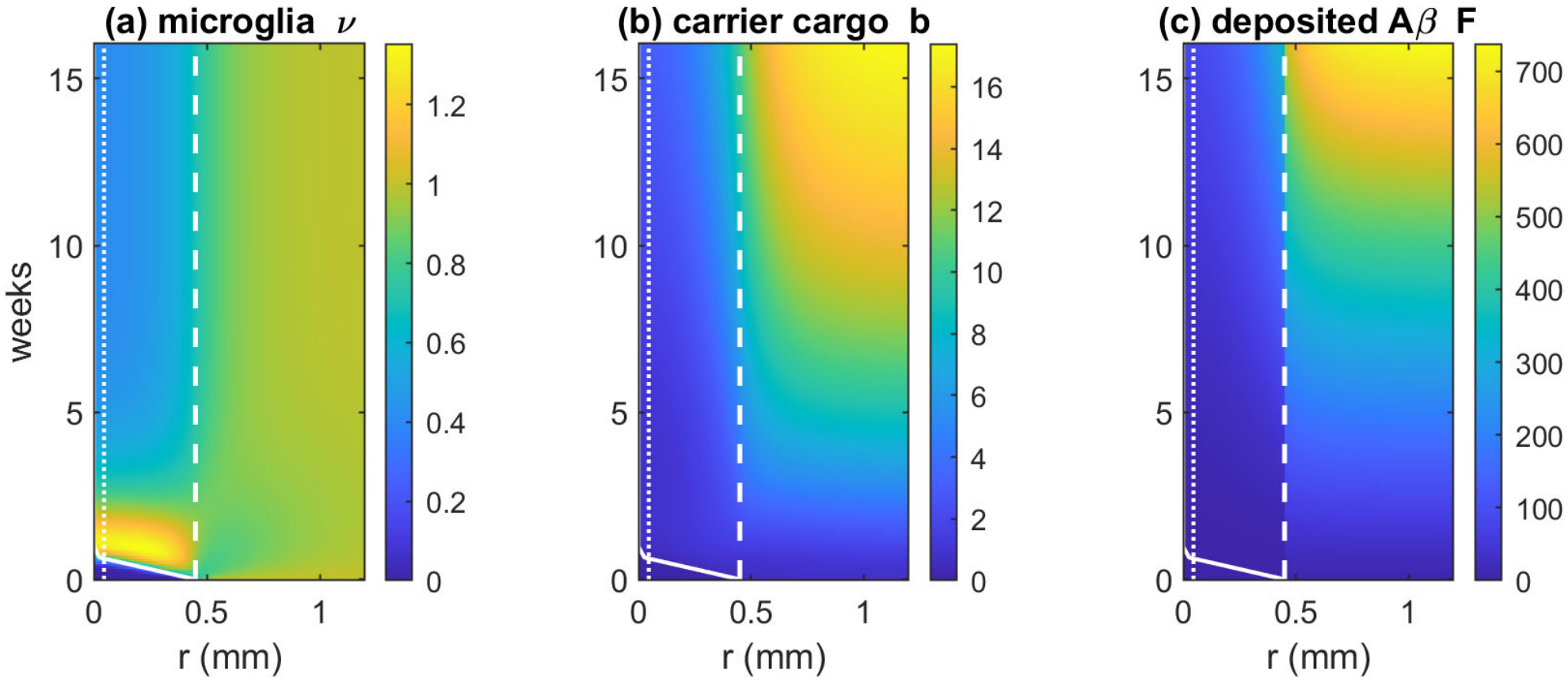

**Figure 4.** Cell entry, cargo transport and deposition across the graft boundary. The panels show microglial density, intracellular Aβ and deposited Aβ as functions of radius and time. The dashed line marks the graft boundary. The solid line traces motion from the rim at the peak drift speed (§3.4) and reaches the center in about 5 days. It provides a distance scale for cell motion. The dotted line marks a point 0.40 mm inside the rim ($r = 0.05$ mm), one host screening length from the boundary.

Soluble Aβ is available much farther in. Its screening length in the graft is 0.66 mm, greater than the 0.45 mm graft radius, and its concentration is nearly uniform across the graft (Fig. S1). Thus a graft can have soluble Aβ throughout and still stain most strongly at the rim. A time series at one site could test the predicted order directly by following cargo arrival, release and subsequent deposit enlargement.

## 5.3 A focal injury draws Aβ-bearing cells into the imaging window

The laser lesion isolates the transport step on a timescale of hours. Imaging shows Aβ-bearing microglia moving toward the injury. In the simulation, the same recruitment concentrates Aβ in the observation window, where the stain detects both intracellular cargo and deposits (§3.6).

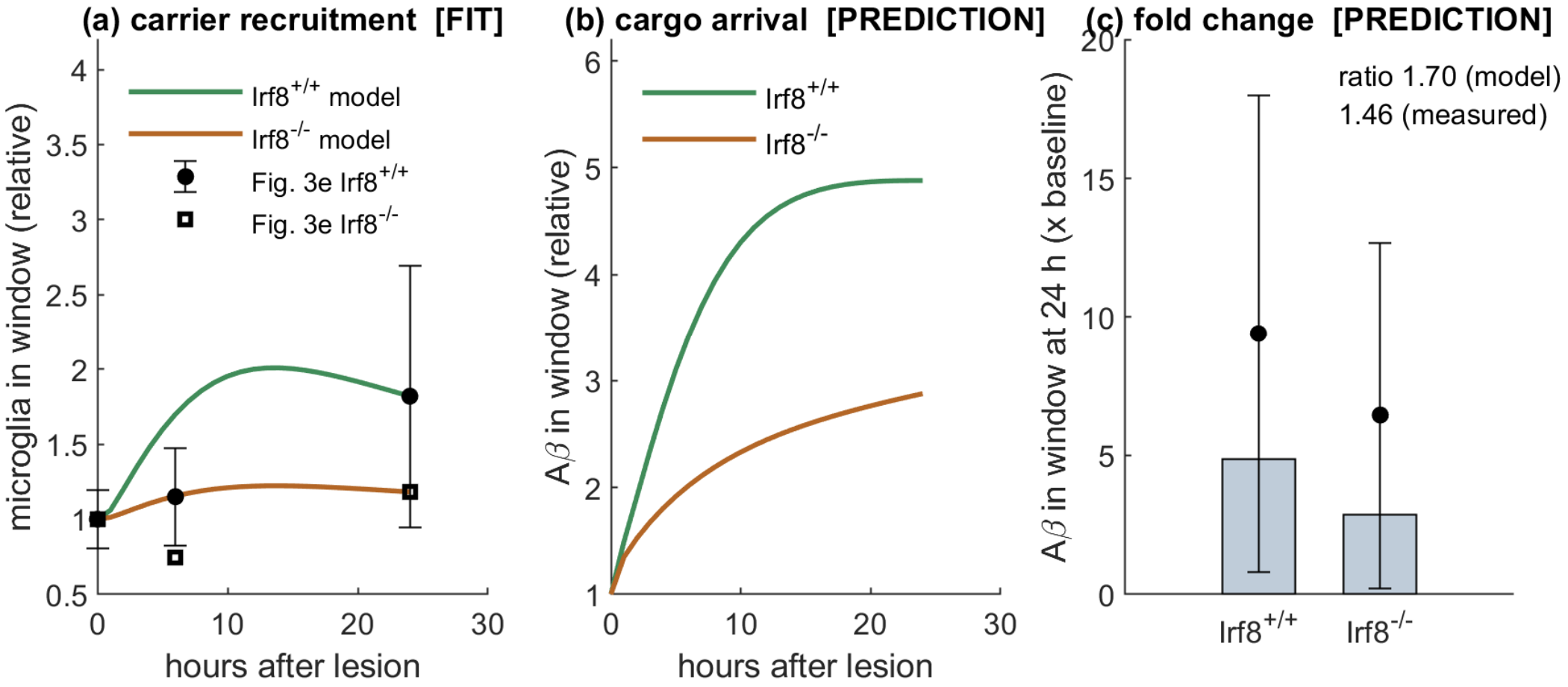

**Figure 5.** Cell recruitment and Aβ accumulation after a cortical laser lesion. (a) Cell counts relative to the initial count in the 150 µm × 150 µm window. Filled circles show control ($Irf8^{+/+}$) mice and open squares show Irf8-deficient ($Irf8^{-/-}$) mice. The 24-h counts were fitted and the 6-h counts were withheld. (b) Predicted Aβ accumulation when the two groups of mice start with the same window burden. (c) Predicted 24-h fold changes and measurements from Fig. 3d of d’Errico et al. [1], with the published scatter. Each fold change is relative to its own pre-lesion value. At 6 h, modeled Aβ fold changes are 3.4 and 2.0 in controls and deficient mice, respectively, compared with measured values of 2.94 ± 1.44 and 1.02 ± 0.25.

Starting both groups of mice at the same Aβ burden gives a 4.9-fold rise by 24 h in controls and a 2.9-fold rise in Irf8-deficient mice. The measured increases were 9.40 ± 8.59 and 6.45 ± 6.24, respectively (Fig. 5). The 24-h cell counts set recruitment in this calculation. The Aβ increases follow from what the recruited cells carry.

The earlier images show where the predicted timing departs from the experiment. At 6 h, cell counts reach 1.70 and 1.15 times baseline in simulations of control and Irf8-deficient mice, respectively, compared with measured values of 1.15 and 0.75. The pre-lesion burden matters when comparing the two groups of mice. With equal starting burdens, the control-to-deficient ratio of 24-h fold changes is 1.70, close to the measured 1.46. Using the lower starting burden that the data imply for the deficient group (§3.6) lowers the modeled ratio to 0.32, reversing the order of the two groups. The absolute 24-h signal differs 15.0-fold experimentally and only 1.7-fold in the simulations with equal starting burdens. Recruitment thus explains how cargo can concentrate at an injury, while its timing and the size of the difference between the two groups of mice remain only partly accounted for (§7.2).

## 5.4 Graft burden reflects the cargo delivered over time

**Control grafts.** In control grafts, the cell population and the deposits follow different time courses (Fig. 6a,b). The injury initially draws microglia into the graft. As the signal fades, their density falls toward the density that graft tissue can sustain.

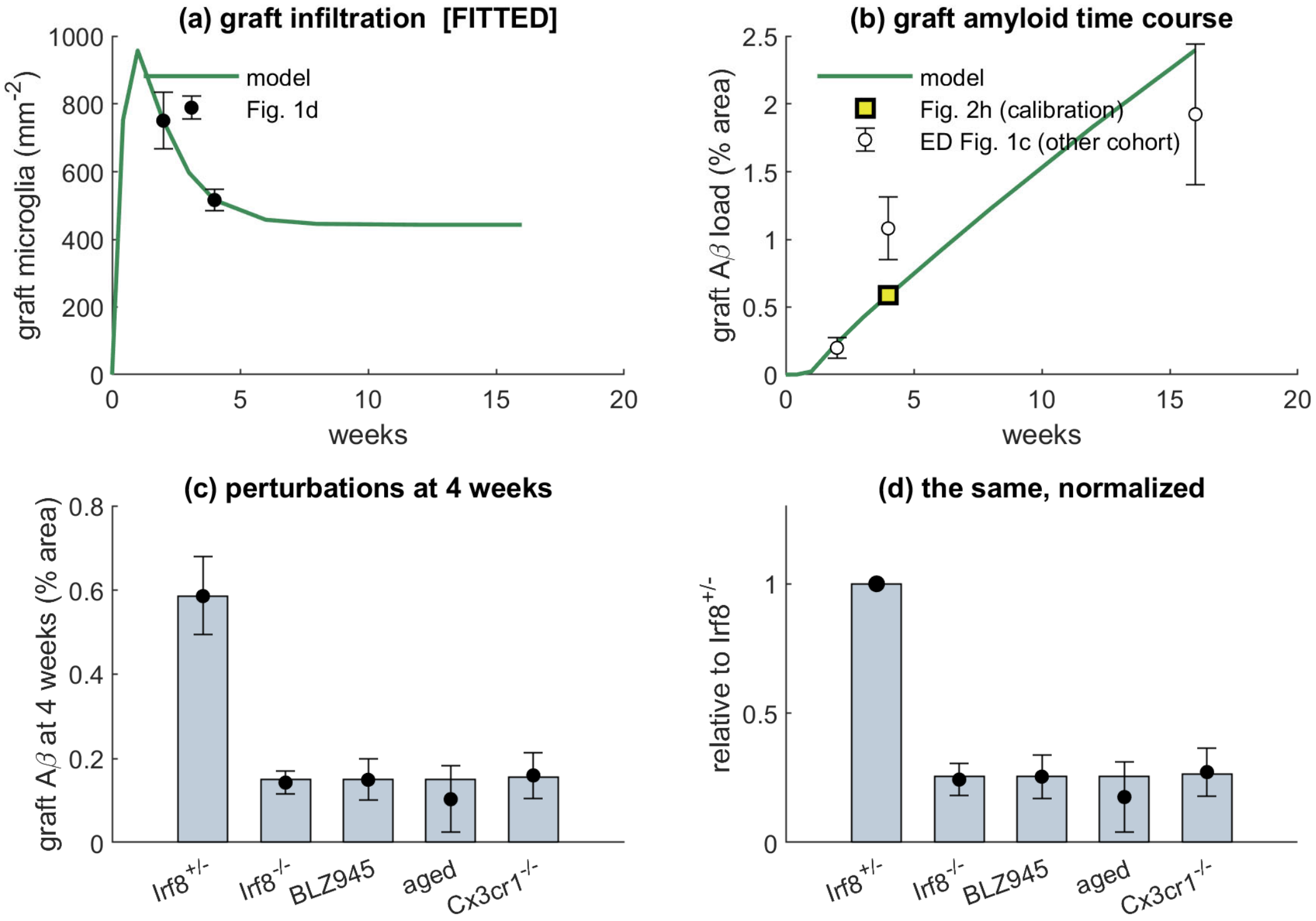

**Figure 6.** Recruitment and amyloid deposition in the graft experiments of d’Errico et al. [1]. (a) Graft cell densities at the two fitted time points. (b) Graft stained area over time. The filled square is the 4-week calibration target from source Fig. 2h. Open circles show a separate cohort (Extended Data Fig. 1c). (c, d) Four-week loads in area units and relative to each cohort’s control. Bars show model values and circles show measurements with ±1 standard error. Panel (d) combines the relative standard errors of treated and control means in quadrature. The normalized control is one by definition. In (c), the $Irf8^{+/-}$ and $Irf8^{-/-}$ points are the source Fig. 2h measurements. For the other groups, the ratios and errors in (d) are scaled by the Fig. 2h control mean. BLZ945 supplies a calibration target, the $Irf8^{-/-}$ load is withheld, and the aged and $Cx3cr1^{-/-}$ bars represent the cargo-handling scenarios described below.

The fitted counts fall from 751 cells $mm^{-2}$ at 2 weeks to 517 cells $mm^{-2}$ at 4 weeks. Deposits already initiated can continue to collect soluble Aβ as the cell count falls.

The predicted stained area accordingly rises from 0.233% at 2 weeks to 0.586% at 4 weeks and 2.397% at 16 weeks. In the separate time-course cohort, the corresponding measurements were 0.198 ± 0.075%, 1.083 ± 0.231% and 1.924 ± 0.519%. The model captures the scale of the increase from 2 to 16 weeks (10.3-fold modeled, 9.7-fold measured). The timing differs, however. From 4 to 16 weeks, staining rises 4.09-fold in the model and 1.78-fold in that cohort. The model therefore overestimates the rate of growth late in the experiment. Its 4-week absolute load was fitted to a different cohort (§4). The time series contains 7, 12 and 12 graft values from 4, 9 and 8 mice at 2, 4 and 16 weeks, so some mice contributed more than one graft. The source data give one value per graft but do not identify the mouse that contributed each graft (§4.2). We therefore cannot average the values for each mouse, estimate uncertainty at the mouse level or test whether the difference between model and measurement is statistically significant. The comparison is descriptive only.

**Microglial depletion.** Reducing the supply of carriers tests the same mechanism from the opposite direction (Fig. 6c,d). Irf8 deficiency and BLZ945 treatment each leave about 13% of the control graft microglial density. Applying the measured Irf8 reduction uniformly to host and graft gives a predicted 4-week load of 0.258 times control, compared with the withheld ratio of 0.244 ± 0.061. The BLZ945 ratio used for calibration was 0.256. Thus, at this depletion level, losing about seven-eighths of the cells reduces stained area by about three-quarters. In the simulation, much of the loss of stain comes from deposits becoming smaller and less visible (§7.1).

Two grafts can reach the same low cell density by different routes. Slowing cell movement keeps most carriers outside, so little cargo crosses the boundary and the 4-week load is only about 0.05 of control. Lowering the graft’s carrying capacity allows cells to keep entering from a more densely populated host. Cells in excess of the local capacity are removed by the logistic term. If their cargo remains in the tissue, the load reaches 0.57–1.0 of control. If it leaves with them, the range falls to 0.38–0.44 (Table S2).

Every scenario in Table S2 ends at the same graft cell density, 0.133 of control. What differs is the cumulative amount of Aβ carried in. Across scenarios, the logarithms of relative cargo import and graft load have a correlation of 0.91. Both a uniform density reduction and a host density of 0.355 of control combined with low graft capacity and weak chemotaxis give loads within one reported standard error of the measurement (0.258 and 0.25–0.29, respectively). Tracking entry over time would distinguish a graft that few cells ever entered from one through which many loaded cells passed.

The amount carried by each cell also matters. In the $Irf8^{-/-}$ host cortex, the mean amount of Aβ per microglial cell was 0.663 times the control value (Extended Data Fig. 6h). We added this reduction to the calculation in which microglial density is 0.133 of control in both host and graft. The model can reach 0.663 in three ways, and each gives a different graft load at 4 weeks relative to the control graft: 0.08 with faster degradation of cargo, 0.12 with slower uptake and 0.21 with faster release. With cargo per cell unchanged, the ratio is 0.258, and the measured ratio is 0.244 ± 0.061. The three results differ because each change leaves a different amount of cargo in a cell when it crosses into the graft (Table S2).

**Aged recipients.** Aging provides an experimental comparison in which graft microglial density stays close to control while amyloid burden falls. We therefore held cell abundance near the control level and examined two other changes together, the uptake of fibrillar Aβ by each cell and the deposits available to it in the host.

For the aged scenario, we set fibrillar uptake to 0.494 of control, using the ratio of intracellular cluster counts measured after cell isolation and 24 h in culture. This ratio stands in for the ratio of uptake rates, which was not measured. Reduced fibrillar uptake with age is consistent with Floden and Combs [20]. We also assumed a host burden of 4.0% stained area and a host deposit density 20 times that in young recipients. Together, these choices give a 4-week aged graft load of 0.258 times control, compared with the measured ratio of 0.177 ± 0.134.

Applying the uptake change alone in young host tissue gives a load ratio of 0.75. Applying the aged host assumptions alone at normal uptake gives 1.01. The much lower ratio when both change (0.258) shows that the effect of uptake depends on the host in which the cell acquires its cargo. In the aged scenario, the higher host deposit density raises the assumed saturation density of sites and lowers the mass at which deposits become compact. Retaining the young saturation density gives a ratio of 1.01. Changing the assumed host burden from 2% to 8% gives graft-load ratios ranging from 0.55 down to 0.12. Section 7.1 and Table S3 show how the observation rule also affects this comparison.

Uptake is one part of the cargo history. Njie et al. [37] observed age-related differences in Aβ internalization by isolated microglia, and Daria et al. [38] found that medium from young microglia promoted plaque clearance in aged slices. Within the aged simulation, lowering the release rate from 0.30 to 0.021 $day^{-1}$ reduces the graft-load ratio from 0.258 to 0.182. We chose the lower rate, which is not a measured value, to illustrate how slower release could bring the predicted ratio close to the measured mean. Measuring uptake and release separately would distinguish these explanations.

**Cx3cr1 deficiency.** The Cx3cr1-deficient recipients in d’Errico et al. [1] illustrate the same distinction especially clearly. Their grafts retained 0.98 of the control cell density but only 0.273 of the control amyloid load. The cell count thus remained nearly normal even as the amount of stained tissue fell by almost three-quarters.

The model gives two routes to this endpoint. Disabling fibrillar uptake leaves less aggregate available for transport and yields a load ratio of 0.267 (Fig. 6c,d). Alternatively, increasing the intracellular degradation rate 24-fold allows cells to take up Aβ but destroys more cargo before it can be released, yielding 0.273. The first calculation is a limiting case. The second was fitted to the measured ratio and accords with the experimental interpretation of enhanced clearance (§7.2).

These alternatives make opposite predictions in the host, where the cells acquire their cargo. Disabled fibrillar uptake raises host stained area by 6%, whereas faster degradation lowers it by 11%. Paired measurements in the host and graft could therefore distinguish two processes that give nearly the same graft image.

Across these comparisons, the same graft cell count can follow very different histories of entry, uptake and release. To connect that history to an observable consequence, we next ask how soon a small cellular contribution to incoming mass can change what appears in a tissue section.

**Table 5.** How well does the model predict Aβ staining? At 4 weeks, $Irf8^{-/-}$ grafts show about one-quarter of the control load in both model and experiment. The model overestimates later growth in a separate cohort. Load is the percentage of tissue area stained for Aβ. Graft and lesion data come from d’Errico et al. [1]. Values after ± denote standard errors. Tables 2 and 3 give the other sources.

| Comparison | Model | Experiment | Interpretation |
| --- | --- | --- | --- |
| **A. Predictions compared with data withheld from calibration** | | | |
| $Irf8^{-/-}$ graft load at 4 weeks, relative to control | 0.258 | 0.244 ± 0.061 | The model assumes equal depletion in host and graft. Other scenarios give 0.05 to 1.0 (Table S2). |
| Graft load at 16 weeks (% area) | 2.40 | 1.924 ± 0.519 | The prediction exceeds the mean for 12 grafts from 8 mice (§5.4). |
| Increase in graft load from 4 to 16 weeks | 4.09-fold | 1.78-fold | The 4-week fit used a different cohort. |

| Comparison | Model | Experiment | Interpretation |
| --- | --- | --- | --- |
| **B. Comparisons that depend on assumptions about cells or the host tissue** | | | |
| Graft load at 4 weeks, aged relative to young mice | 0.258 | 0.177 ± 0.134 | This illustrative scenario uses assumed values for host burden and plaque density and a proxy for uptake (§5.4). It is not a test of the model. |
| $Cx3cr1^{-/-}$ graft load at 4 weeks, relative to control | 0.267 with fibrillar uptake blocked | 0.273 | Blocking fibrillar uptake raises host staining by 6%. Fitting the degradation rate to a graft load ratio of 0.273 lowers host staining by 11% (§7.2). |
| Laser lesion at 24 h, $Irf8^{+/+}$ to $Irf8^{-/-}$ ratio of Aβ fold changes | 1.70 with equal starting loads | 1.46 | Two parameters were fitted to the cell counts. Different initial burdens give a ratio of 0.32 (Table S4). |
| **C. Predictions awaiting direct measurements** | | | |
| Graft load at 16 weeks if cells migrate but cannot take up or release Aβ (% area) | $1.6 \times 10^{-11}$ | Unmeasured | Diffusion alone yields negligible stain at the assumed nucleation rate. |
| Host load at 4 weeks after removing 95% of microglia, relative to undepleted host | 1.05 | No matched area measurement | Host staining rises by 5%. A plaque count cannot test a change in area. |
| **D. Measurements used to fit the model** | | | |
| Microglia in control grafts at 2 weeks (cells $mm^{-2}$) | 751 | 751 ± 84 | Used to fit the strength of directed migration. |
| Microglia in control grafts at 4 weeks (cells $mm^{-2}$) | 517 | 517 ± 32 | Used to fit the graft carrying capacity. |
| Soluble Aβ in the host at 4 weeks, relative to deposit-free tissue | 0.20 | 0.20 (target, Table 2) | Used to fit the rate at which deposits take up soluble Aβ. |
| Control graft load at 4 weeks (% area) | 0.586 | 0.586 ± 0.093 | Used to fit the conversion from mass to stained area. |
| BLZ945 graft load at 4 weeks, relative to vehicle control | 0.256 | 0.256 ± 0.083 | Used to fit the average mass released per new deposit. |
| **E. What follows from calibration or the choice of model?** | | | |
| Mean percentage drop in graft load per 1% loss of microglia over the depletion interval (power-law exponent) | 0.67 | 0.69 ± 0.12 | The weighted mean combines BLZ945 and $Irf8^{-/-}$ data. Only the BLZ945 load was used to fit the seeding parameter (§5.5). |
| Host deposit density estimated from plaque counts (deposits $mm^{-3}$) | 857 before and after depletion | Control 857, $Irf8^{-/-}$ 915 ± 131 | At the assumed site limit ($c_{\text{sat}} = c_h$), Eq. (11) keeps the count fixed even after depletion (Table 3). The control value is an input, not a prediction. |

## 5.5 A small cellular share of delivery changes when deposits become visible

The mass balance and the staining threshold answer different questions about the same graft. Integrating the two inward boundary fluxes in Eq. (18) over time assigns 10.5% of cumulative net Aβ entry to cells and 89.5% to soluble diffusion by week 4.

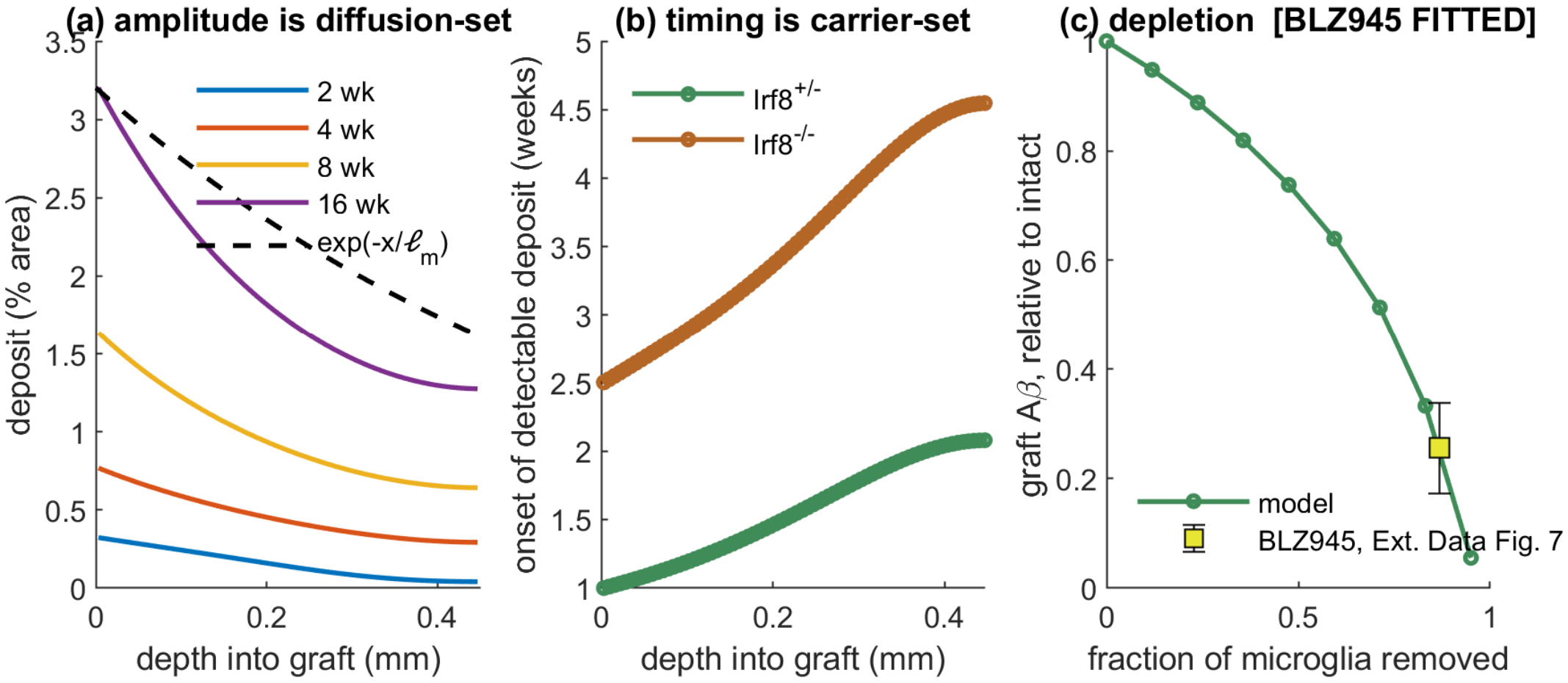

**Figure 7.** How graft staining depends on depth and on the number of microglia. (a) Deposit profiles at four times, plotted against depth into the graft, $x = R_g - r$. Here $r$ is the distance from the graft center and $R_g$ the graft radius, so $x = 0$ at the graft boundary and $x = R_g$ at the center. The dashed curve shows an exponential envelope with the graft screening length $\ell_m = 0.66$ mm. (b) Time to reach the local staining threshold in control ($Irf8^{+/-}$) and $Irf8^{-/-}$ grafts. (c) Four-week graft load as a function of the fraction of microglia removed. The seeding yield $m_{\text{seed}}$ was fitted to the BLZ945 point.

By week 16, the cellular share reaches 15.4% and remains between 12.5% and 17.7% across the reported one-at-a-time input changes. These fractions describe how Aβ entered the tissue. Once inside, it can pass among soluble, intracellular and deposited pools.

The consequence of delivering a seed is clearest in the timing. In the control simulation, local stained area reaches the assumed 0.05% detection threshold at 1.00 week near the rim, 1.54 weeks at mid-depth and 2.08 weeks near the center (Fig. 7a,b). With the baseline Irf8-deficient cell density, even the rim takes 2.5 weeks to reach the same threshold. Thus the control center becomes detectably stained before the depleted rim, even though the rim is closest to the host supply. Each detection time includes both the wait for initiating material and the growth needed for a deposit to become visible.

The effect of losing another carrier depends on how many remain (Fig. 7c). We express this dependence as an exponent: the percentage by which the graft load falls when the cell density falls by 1%. Across simulations spanning 0–95% depletion, this exponent rises from about 0.4 near control to above 1 beyond 87% depletion. Near control, a 1% loss of cells therefore lowers the predicted stained area by about 0.4%. Under severe depletion, a 1% loss of the remaining cells lowers it by more than 1%. The Irf8 and BLZ945 comparisons span nearly the same interval and give exponents of 0.70 and 0.67 averaged over it (weighted mean $0.69 \pm 0.12$, compared with 0.67 modeled). Intermediate depletion levels would test how the exponent changes between these endpoints.

## 5.6 Uptake lowers host burden while release promotes deposition in the graft

A cell can remove Aβ from a site that already has plaques and release it where a growth surface is scarce. At 4 weeks, enabling uptake and release lowers host stained area by 0.10 percentage points and raises graft stained area by 0.59 points relative to inert carriers (Fig. 8a).

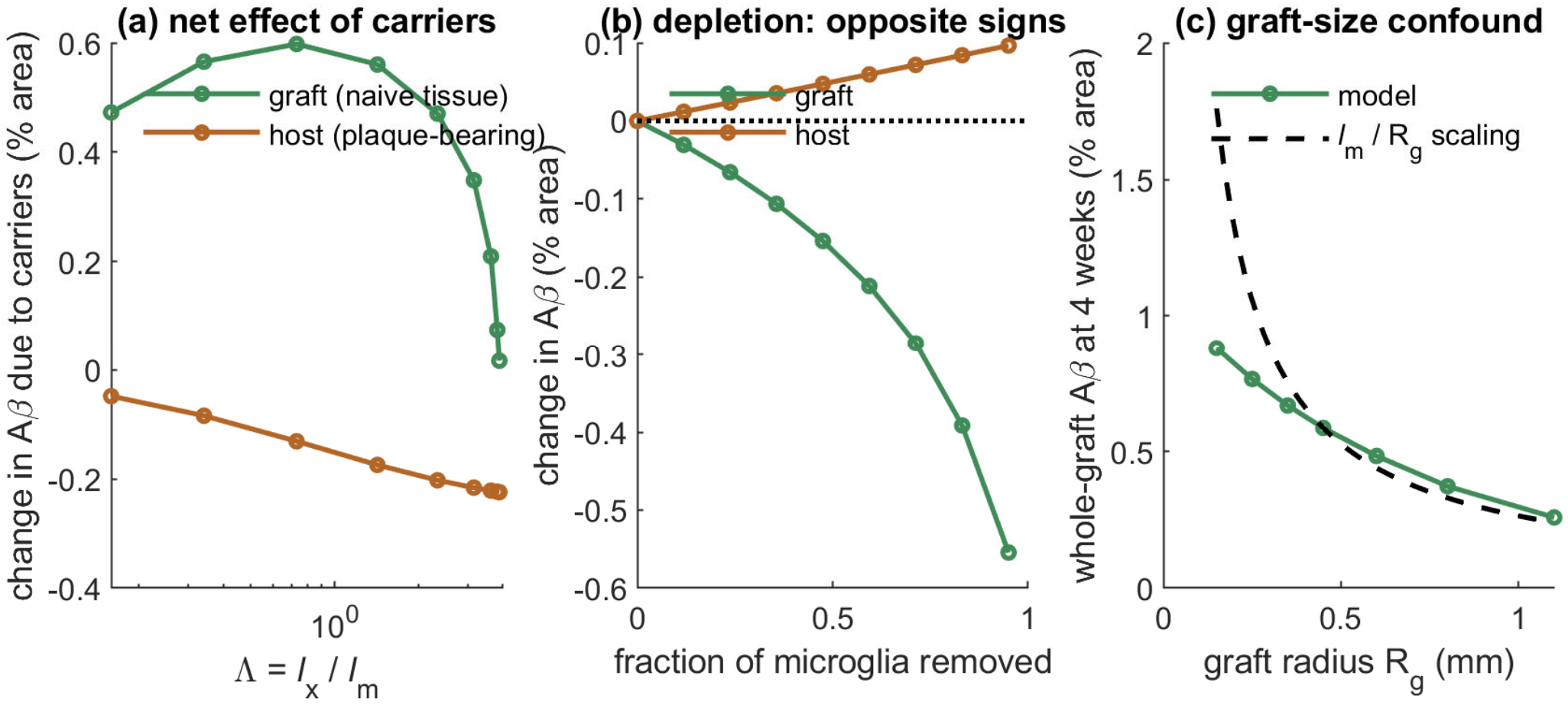

**Figure 8.** Four-week effects of microglial transport and graft size. (a) Change in stained area with active versus inert carriers in host and graft, plotted against the displacement ratio $\Lambda = \ell_x/\ell_m$ of Eq. (17). This ratio compares how far a cell carries its cargo, $\ell_x$, with how far soluble Aβ spreads before it is lost, $\ell_m$. We varied $\Lambda$ by changing the release rate $k_r$ from $10^{-3}$ to 1 $day^{-1}$. The baseline displacement ratio is 0.46. (b) Changes in host and graft stained area with depletion, relative to their respective undepleted values, in percentage points. (c) Whole-graft stained area as a function of radius, compared with the large-graft scaling $\ell_m/R_g$.

By 16 weeks, the corresponding changes are a 0.3-point decrease and a 2.4-point increase. Depleting 95% of the cells gives the complementary response. At 4 weeks, the stained fraction of the graft falls from 0.59% to 0.03%, while that of the host rises from 1.85% to 1.95% (Fig. 8b).

The modest host response has a biological counterpart. Grathwohl et al. [26], Spangenberg et al. [27] and Olmos-Alonso et al. [39] reported limited changes in established plaque burden after microglial depletion or, in the last study, prolonged inhibition of proliferation. In the graft experiments, d’Errico et al. [1] likewise found similar host plaque counts across Irf8 genotypes. These comparisons concern different protocols and readouts. The specific model prediction is that depletion has a much larger proportional effect on stained area in newly seeded tissue than in plaque-bearing tissue.

The predicted gain in graft staining also depends on where cargo is released. In Fig. 8a, varying the release rate changes how long an aggregate stays inside its carrier and hence how far it can travel. The graft gain is largest at an intermediate displacement ratio and falls as this ratio rises further. Longer retention can carry Aβ farther while leaving less of it released in time to support growth by week 4.

The size of the graft also limits its load. The load is the percentage of stained area averaged over the whole graft [Eq. (14)]. Soluble Aβ from the host penetrates about one screening length $\ell_m$ into the graft, so deposits grow mainly in a layer of about that thickness beneath the boundary. In a graft much larger than $\ell_m$, this layer is a small part of the volume, and its share is proportional to $\ell_m/R_g$. The load therefore falls approximately in proportion to $\ell_m/R_g$ as the graft radius $R_g$ increases (Fig. 8c). The baseline graft, with $R_g = 0.45$ mm and $\ell_m = 0.66$ mm, is smaller than its screening length, so this limit does not apply to it.

### 5.7 Cell abundance and uptake per cell jointly control graft staining

The diagonal bands in Fig. 9a show why cell counts alone give an incomplete account of graft burden. The star marks the control. Points below it represent fewer carriers, and points to its left represent less uptake per carrier. Either change lowers graft stained area.

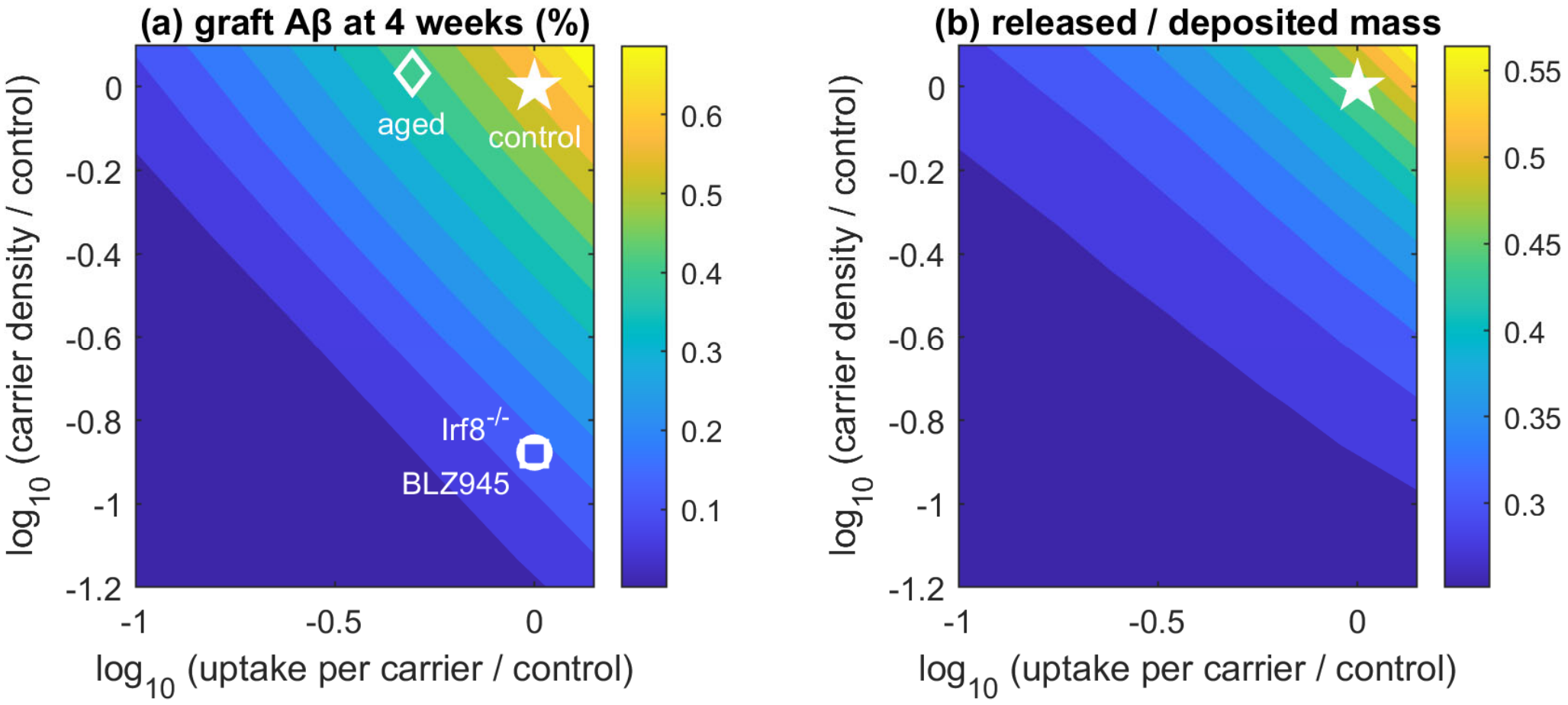

**Figure 9.** Four-week response to varying carrier density and Aβ uptake per carrier in a young host. (a) Graft stained area. (b) Cumulative insoluble cargo released within the graft divided by deposited mass present there at week 4. Both axes are logarithms of ratios to control. Each marker is placed at the uptake per carrier (horizontal axis) and the carrier density (vertical axis) of one experimental group, and the color beneath it in panel (a) is the stained area that the model gives for those two values. The star marks control, where both ratios equal 1. The circle ($Irf8^{-/-}$, density 0.133 of control) and the square (BLZ945, 0.132) lie directly below the star and nearly coincide: the model assigns these groups fewer carriers and unchanged uptake per cell. The diamond (aged recipients) lies to the left of the star: uptake per carrier is 0.494 of control, the value of $\varphi_{\text{aged}}$ that stands in for the unmeasured uptake (Table 2), and the density is nearly unchanged (1.08). In this figure, soluble and fibrillar uptake vary together and the host is young, whereas the aged scenario in §5.4 changes the host and varies fibrillar uptake alone, so the color beneath the diamond is not the aged prediction of §5.4.

Points along a band have similar loads because greater uptake per cell can partly compensate for fewer cells. The Irf8-deficient and BLZ945 groups lie close together on the density axis, whereas the aged uptake proxy lies mainly along the uptake axis. In Fig. 9b, increasing either quantity also raises cumulative insoluble release relative to the deposited mass present at week 4. This ratio records how much cargo passed through the release pathway. More cells, or more cargo per cell, can supply more initiating material. Once a site is seeded, its deposit can keep growing from the much larger soluble influx.

## 6 Biological predictions that distinguish seeding from mass supply

The strongest biological prediction concerns the fate of cargo after a cell crosses the graft boundary. At the modeled rates, releasing an aggregate gives soluble Aβ a site at which to accumulate. A cell can thus determine where a deposit starts even if diffusion supplies most of the Aβ entering the tissue. The graft and lesion images already show cells moving with cargo. The step still to observe is a released aggregate becoming the site of subsequent growth.

A time series at identified sites would separate the steps. Near the rim, release should precede local enlargement. Farther in, the same sequence should occur later, even where soluble Aβ is already available. Finding deposits that consistently enlarge before cargo reaches their sites would challenge this explanation. A single rim-heavy image fits both cellular seeding and other mechanisms fed from the graft boundary.

The same cargo history connects two observations that otherwise seem at odds. Uptake can lower burden near an established plaque, while release can raise it in previously unaffected tissue. The outcome depends on whether the cell degrades its cargo, where it releases it and whether a growth surface already exists there. The displacement ratio $\Lambda$ of Eq. (17) compares only how far cells carry their cargo with how far soluble Aβ spreads; it does not capture these three factors. Extending this reasoning to tau [15] would require the corresponding uptake, release and detection kinetics.

Three measurements would connect this mechanism to histology. Following labeled cargo through extracellular release would identify candidate initiation sites. Counting deposits and measuring their volumes in three dimensions at successive times would distinguish the appearance of new sites from the enlargement of existing ones. Measuring stained area in both host and graft after removing different fractions of the microglia would test two predictions. In the Irf8-deficient and BLZ945 experiments, about 13% of the cells remained, so the data cover only one level of depletion. In the graft, the model predicts that stained area does not fall in proportion to the number of cells removed: a 1% loss of cells lowers it by about 0.4% near control and by more than 1% once few cells remain (Fig. 7c). In the host, which already has plaques, the model predicts a much smaller change, a rise of about 5% even when 95% of the cells are removed (Fig. 8b).

The proposed amplification has a biochemical basis in assays of surface-catalyzed Aβ42 aggregation [2]. We assume its effective rate in graft tissue. Evidence that a cell delivered an aggregate, evidence that this aggregate started a deposit and evidence about what fed its subsequent growth answer separate biological questions.

# 7 What limits inference from the present experiments?

## 7.1 How much of a change in stained area reflects a change in deposits?

In the baseline Irf8-deficient graft, stained area falls to about one-quarter of the control value, although the number term in the area calculation changes little. The 0.258 area ratio factors into 0.99 from the number term, 0.35 from conversion of deposited mass to projected area and 0.75 from visibility. Small deposits can therefore account for a large loss of stain. With all other inputs fixed, changing the half-visibility mass $\mu_{\mathrm{det}}$ from 10 $m_{\mathrm{seed}}$ to 5 or 20 $m_{\mathrm{seed}}$ gives load ratios of 0.33 and 0.11, respectively (Table S1), compared with the measured ratio of $0.244 \pm 0.061$. Because the baseline threshold scales with $m_{\mathrm{seed}}$, fitting the released mass per initiation also changes when a deposit becomes visible.

The accuracy of the geometric approximation also changes with time. Section 3.3 gives the expected stained area fraction as the sum of two terms. The first is for deposits whose centers lie inside the section.

The second is for deposits whose centers lie just outside it: sectioning cuts through these, and only a part of each, a spherical cap, remains in the section (Fig. 1b). Equation (14) retains only the first term. We call the expression with both terms the full section relation. Solving it for the deposit diameter in the initial host, with $T = 25$ μm, the assumed initial burden of 0.20% and the visibility factor $\psi$, gives approximately 10 μm. Because deposit mass is proportional to the cube of the diameter, the modeled mean deposit masses imply diameters of 28 μm in the host at 4 weeks, 16 μm in the graft at 4 weeks and 32 μm in the graft at 16 weeks. Once deposits approach the section thickness, the thick-section approximation in Eq. (14) loses accuracy. The model also implies a size at which a deposit becomes half visible. Converting the half-visibility mass $\mu_{\text{det}}$ to a diameter with the full section relation gives 7.6 μm. This value could be compared with the smallest deposit that the images can show. That size depends on the resolution of the microscope and on thresholding, the step of image analysis in which a pixel is counted as stained only if its brightness exceeds a chosen cutoff.

We tested how much of the biological interpretation survives a different way of predicting stain. Table S3 lists six alternatives. Two change the section geometry: the full section relation at $T = 25$ μm, and the planar limit $T = 0$, in which stained area is proportional to mass. Two change how sharply a deposit becomes visible as it grows. In the visibility factor $\psi$ of Eq. (14), the ratio $\mu_{\text{det}}/\mu$ is raised to the power 3; we call this power the visibility exponent and replace it by 2 or by 6. With an exponent of 2, $\psi$ rises gradually, from 0.20 at half the mass $\mu_{\text{det}}$ to 0.80 at twice $\mu_{\text{det}}$. With an exponent of 6, it rises abruptly, from 0.02 to 0.98. The baseline values are 0.11 and 0.89, and $\psi = 0.5$ at $\mu_{\text{det}}$ in every case. The last two alternatives count intracellular Aβ in two different ways. For each alternative, we fitted $k_a$, $c_F$ and $m_{\text{seed}}$ again to the same three measurements as in §4: the 80% depletion of soluble Aβ in the host, the control graft load of 0.586% of area at 4 weeks and the BLZ945 load ratio of 0.256. We refer to these as the three targets. Carriers still supplied 10–13% of net delivery by 4 weeks and 15–16% by 16 weeks. Deposition with inert carriers stayed below detection. Under every alternative, the load ratio for Irf8-deficient mice also stayed close to the ratio for BLZ945-treated mice. This is expected, because the two groups have nearly the same density of microglia in the graft and $m_{\text{seed}}$ is fitted to the BLZ945 ratio each time. The Irf8 comparison therefore cannot show which of the alternative rules for predicting stain is correct.

Other results change substantially. One is the graft load in aged recipients relative to young recipients at 4 weeks, which we call the aged ratio (§5.4). It is 0.258 with Eq. (14) and 0.177 ± 0.134 in the experiment. Across the alternatives it ranges from 0.01, with visibility exponent 6, to 1.7, when all intracellular Aβ is counted as stain. A value above 1 would mean more staining in aged than in young recipients, the opposite of what was observed. Another is the graft load at 16 weeks, which ranges from 1.8% to 4.7%, compared with 1.924 ± 0.519% measured. The full section relation gives 3.11% at 16 weeks, a 5.3-fold increase from 4 weeks. Equation (14) gives a 4.1-fold increase, compared with the measured 1.78-fold increase. Correcting the section geometry thus increases the late-time discrepancy. None of these rules accounts for overlapping deposits, nonspherical shapes or image thresholding.

The model predicts a shift from adding sites to enlarging deposits. By 4 weeks, the graft deposit density approaches 857 sites $\text{mm}^{-3}$. From then to week 16, mean deposit mass rises more than eightfold. Serial three-dimensional measurements of counts and volumes could test this shift independently of total stained area. Converting measured volumes to masses would also require an estimate of the mass density of the deposited material.

Intracellular staining also needs measurement. The largest modeled cargo per cell is about one-ninth of $\mu_{\mathrm{det}}$. Treating each cell’s cargo as one object under Eq. (14) gives a visibility factor near 0.001 and increases the stained fraction of the graft by less than 0.002 percentage points. Counting all cargo as stained area instead adds 0.35 percentage points at 4 weeks before refitting. After refitting, the same three conclusions hold across observation rules, but the 2-week load becomes 0.38%, compared with 0.198 ± 0.075% measured (Table S3). Separating extracellular deposits from intracellular staining would reduce this uncertainty. A discrepancy could arise from initiation, growth or observation assumptions rather than one uniquely identifiable rate.

## 7.2 Which aspects of cargo handling do the lesion and Cx3cr1 data constrain?

In the lesion, the relevant question is how much aggregated Aβ enters the imaging window as cells accumulate. Two unknowns affect the answer. Each animal’s initial Aβ burden sets the denominator of its fold change, and the comparison assumes that Thiazine Red area is proportional to intracellular cargo plus deposited mass. The ratio of the measured 24-h fold changes is 9.40/6.45 = 1.46, compared with 1.70 in the equal-baseline model. Both measured fold changes have substantial uncertainty, and dividing by the initial value preserves the influence of that value on a nonlinear response.

The simulations need the percentage of the imaging window that was stained before the lesion; we call it the baseline. It was not reported, so we estimated it from two mean values in Fig. 3 of d’Errico et al. [1]. In control mice, the stained area at 24 h was 153.7 $\mu m^2$ and had risen 9.40-fold since the lesion, which gives 153.7/9.40 = 16.35 $\mu m^2$ before the lesion, or 0.073% of the 150 μm × 150 μm window. This is a ratio of two group means, and it need not equal the mean of the values in individual animals. The same calculation for $Irf8^{-/-}$ mice gives 0.007%, from an area of 10.2 $\mu m^2$ and a fold change of 6.45 ± 6.24, so that estimate is particularly uncertain. The main comparison uses 0.073% for both control and $Irf8^{-/-}$ mice.

Table S4 examines genotype-specific baselines and other effects of Irf8 deficiency. Using the lower $Irf8^{-/-}$ baseline alone gives a 24-h fold change of 15.4, a genotype ratio of fold changes of 0.32, and a ratio of absolute amounts of 2.5 rather than the measured 15.0. In two further cases in Table S4, $Irf8^{-/-}$ microglia carry less Aβ per cell, because they take up less of it or degrade it faster (as in Table S2), and they also move more slowly, both at random and toward the lesion. We compare these cases with three measurements. First, Aβ in the imaging window of $Irf8^{-/-}$ mice increased by a factor of 6.45 ± 6.24 in 24 h; the two cases give factors of 5.0–5.6. Second, the increase in control mice was 1.46 times the increase in $Irf8^{-/-}$ mice; the two cases give 0.9–1.0 times. Third, at 24 h the window in control mice contained 15.0 times as much Aβ as the window in $Irf8^{-/-}$ mice; the two cases give 8–9 times. At 6 h, however, Aβ in the $Irf8^{-/-}$ window had not yet increased in the experiment (a factor of 1.02 ± 0.25), whereas the two cases give factors of 3.2–3.4. In a final case, we assume that the tissue around the lesion holds one-tenth as much plaque in $Irf8^{-/-}$ mice as in controls. The increase in control mice is then about 1.5 times the increase in $Irf8^{-/-}$ mice, and the control window contains about 12 times as much Aβ. However, plaque counts are similar in the two genotypes, so the experiment does not support this assumption.

Thus the lesion images establish movement of Aβ-bearing cells and are compatible with contributions from both lower cargo and lower motility in Irf8-deficient tissue. How much Aβ the cells bring to the lesion remains uncertain for two reasons. First, a fold increase is the amount of Aβ in the window after the lesion divided by the amount there before it, and the amount before the lesion is not available for each animal. Measuring it in each animal would remove this uncertainty. Second, the amount after the lesion is measured as the area stained by Thiazine Red, and it is not known how this area relates to the Aβ inside microglia and to the Aβ in deposits. Relating the stained area to each of the two separately would remove the second uncertainty.

The Cx3cr1-deficient graft shows why the fate of internalized cargo matters. Its cell density is 0.98 of control, but its amyloid load is 0.273 of control. d’Errico et al. [1] attributed the lower load to faster removal of Aβ by Cx3cr1-deficient microglia, as Liu et al. [40] had reported earlier. In the model, preventing fibrillar uptake ($\varphi = 0$) gives a similar load ratio, 0.267. This limiting calculation reduces material available for transport and conflicts with the proposed increase in clearance.

Faster degradation of cargo by microglia can also account for the measured load in Cx3cr1-deficient grafts, 0.273 of control, because less cargo remains available for release in the graft. Raising $k_d$, the rate at which microglia degrade their cargo in lysosomes, from 0.03 to 0.72 $\text{day}^{-1}$ gives a modeled graft load ratio of 0.273 relative to control, equal to the measured value. This 24-fold increase was chosen to match the measurement; with other inputs fixed, load ratios within one reported standard error of the measurement correspond to 18- to 34-fold increases. Faster degradation lowers host load by 11%, whereas disabled uptake raises it by 6%. Measuring the amyloid load in both the host and the graft of the same animals could therefore tell the two explanations apart. Neither calculation shows which rate the loss of the Cx3cr1 gene actually changes in microglia.

A cell can contain little Aβ because it takes up little, because it degrades cargo quickly or because it releases cargo quickly. A single measurement of intracellular Aβ cannot distinguish these histories. Likewise, Irf8 deficiency and BLZ945 sample almost the same endpoint density. Separate host and graft measurements over time would give the perturbations more power to identify which step has changed.

## 7.3 The host sets the supply at the graft boundary

The amount of amyloid in the host brain at the time of grafting was not measured in the mice that received grafts. We assume that 0.20% of the host area is stained at that time. The model then predicts that 1.85% of the host area is stained 4 weeks later, when the recipients are about 3 months old. Published measurements of the stained area at this age cannot establish whether these values are accurate. Grathwohl et al. [26] report that approximately 2% of the neocortex is stained in APPPS1 mice, a different transgenic line, at 3–4 months. Bader et al. [32] report only 0.08% in 3-month-old 5xFAD mice, the same line used for the graft recipients. Their antibody binds to a different region of the Aβ peptide than 6E10 does. Differences in transgene, stain and processing prevent validation of the assumed burden from these values. A matched host measurement is important because host deposits affect both cargo loading and soluble supply.

Several other inputs are transferred between measurements. Host deposit density is inferred from Thiazine Red plaque counts using an assumed 20 µm diameter, then used to set saturation density in the 6E10-related model. The injury signal $s$, which draws microglia toward the graft in the model, does not correspond to the measured concentration of any substance. The speed at which it moves the cells is fitted to the cell count at 2 weeks. Short-term imaging studies of how microglial cell bodies move [34, 35] cannot show whether cells keep moving at such a speed over weeks. The *in vivo* graft cohorts were female, while the isolated-cell aging assay included mice of both sexes; sex-dependent effects are unresolved.

The host-derived pool also defines what the predicted transport shares mean. The 6E10 antibody detects human Aβ/APP-related immunoreactivity. Our three pools follow effective soluble, deposited and intracellular Aβ. Host APP fragments and co-aggregation with endogenous murine Aβ from graft cells could contribute to staining in a section through mechanisms outside these balances.

Finally, the model treats the graft as a sphere of radius 0.45 mm, whereas real grafts have irregular shapes. We estimated this radius from the size of the grafts in the published images of tissue sections. It is smaller than the radius of a sphere holding the injected volume, which would be 0.89 mm for the injected 3 µL. The reason is that the injected volume was a suspension of approximately 20,000 cells [1]: nearly all of it was the liquid carrying the cells, and the graft is the tissue that the cells formed afterward. An irregular graft has more boundary area per unit volume than a sphere of the same volume, so its interior lies closer to the host. This would change how much Aβ enters it by both routes, diffusion and transport by cells. The only information on graft shape comes from the published images of tissue sections from the graft experiments. A section is a slice 25 µm thick, so each image shows the outline of a graft in one plane and not its shape in three dimensions. From such outlines we cannot calculate how much the irregular shape changes the graft load or its variation with depth.

## 7.4 Which conclusions depend on the assumed rates and growth laws?

In Eq. (2), the rate at which deposits grow is proportional to their accessible surface $S$, however much surface is present. In tissue, deposits that lie close together draw on the same local supply of soluble Aβ, so each would grow more slowly than a deposit on its own. Equation (2) does not include this competition between neighboring deposits. The code contains an alternative growth rule that does: it replaces $S$ in Eq. (2) by $S/(1 + S/S_c)$, where $S_c$ is a constant. Growth is then proportional to $S$ while $S$ is much smaller than $S_c$, and it levels off when $S$ is much larger than $S_c$. All results in this paper use Eq. (2) as written, which corresponds to $S_c = \infty$. The limit on the number of deposits in Eq. (11) and the rule for predicting stained area are separate features of the model and do not stand in for this competition. We did not test the alternative rule. Doing so would require choosing a value of $S_c$, fitting $k_a$, $c_F$ and $m_{\text{seed}}$ again to the three targets, and then comparing how deposits start and how much Aβ each route delivers. The tests of alternative rules for predicting stain (Table S3) address a different uncertainty, so they do not show that our conclusions would survive this change.

Fitting every rule to the same three targets still does not show which rule for predicting stain is correct. An example is the rule in Table S3 that takes stained area to be proportional to deposited mass. Across the allowed values of the seeding yield $m_{\text{seed}}$ (Table S3), the closest this rule comes to the measured BLZ945 load ratio of 0.256 is 0.206. It then gives a load ratio of 0.208 for Irf8-deficient mice, a stained host area of 3.21% and a graft load of 4.66% at 16 weeks. Both load ratios are nevertheless within one standard error of the measured values, $0.256 \pm 0.083$ for BLZ945 and $0.244 \pm 0.061$ for Irf8 deficiency. The depletion experiments therefore cannot show that Eq. (14) is better than this simpler rule. The two rules differ more in the stained area of the host and in the graft load at later times, so measuring these in the same animals would distinguish them more clearly.

Removing microglia with a drug can also change which kinds of microglia remain. The model treats all microglia alike, so depletion removes cells with and without cargo in the same proportion. Spangenberg et al. [27] found, however, that inhibiting CSF1R, the receptor that BLZ945 blocks, removed a smaller fraction of plaque-associated microglia than of other microglia. If BLZ945 acts in the same way here, lowering the total number of cells by a given fraction would lower the number of Aβ-carrying cells by a smaller fraction. The seeding yield $m_{\text{seed}}$ is fitted to the BLZ945 experiment, so its fitted value would partly compensate for this difference and would differ from the true mass needed to start a deposit.

Equation (4) removes microglia wherever their density is above the carrying capacity $K_v$. The model must also specify what happens to the Aβ that the removed cells carried. In the standard version of the model, this Aβ stays in the tissue and is shared among the remaining cells. We also tested the other choice, in which the Aβ is removed together with the cells. The graft experiments found no prominent cell death among graft microglia (Table 2), which favors this second choice. With no other change, the graft load of control mice at 4 weeks then falls from 0.586% to 0.499% of area. Because 0.586% is one of the three targets, we fitted $k_a$, $c_F$ and $m_{\text{seed}}$ again so that the revised model reproduced all three. After this fit, microglia carry 11.0% of the net Aβ delivered to the graft by 4 weeks and 18.4% by 16 weeks, compared with 10.5% and 15.4% in the standard version. The stained host area at 4 weeks is 2.16%, compared with 1.85%. The choice therefore changes the main results only moderately. Its effect is larger in the calculations for Irf8-deficient mice in which the density of microglia is higher in the host than in the graft (Table S2).

The calibration assigns parameters to particular measurements. It yields no joint distribution for those parameters, and varying them one at a time misses combinations that compensate for one another. Concentration-resolved data can separate aggregation mechanisms [2], but equivalent measurements are unavailable in graft tissue. Even $c_F$, which only converts between deposited mass and stained area, affects the results. The amount of amyloid in the host at the time of grafting is specified as a stained area, 0.20%, and $c_F$ converts it to the deposited mass with which the simulation starts. A different value of $c_F$ therefore means a different amount of Aβ in the host at the start as well as a different scale for the results.

Quantifying uncertainty in the cellular share of delivery therefore requires joint variation of host burden, uptake, homogeneous nucleation and deposit visibility. Measurements that constrain host and graft separately would make that calculation more informative. The present percentages describe the calibrated model, and the dependence of visible deposition on cells is conditional on its kinetics.

## 8 Conclusions

A small amount of material can determine where much more material accumulates. In the calibrated graft model, an aggregate released by a microglial cell supplies a growth surface to previously deposit-free tissue. Soluble Aβ can then join that deposit. Microglia carry only 10.5% of the net Aβ that enters the graft by 4 weeks and 15.4% by 16 weeks; diffusion of soluble Aβ supplies the rest. Yet when the microglia in the model are not allowed to take up or release Aβ, almost no deposits form in the graft. After 16 weeks, the stained area is $1.6 \times 10^{-11}\%$ of the graft, far too small to be detected, compared with 2.397% when the cells take up and release Aβ normally.

The measured Irf8-deficient graft load is compatible with this sequence if microglial density falls similarly in host and graft. Other transport histories lead to the same final cell density and different graft burdens. The lesion response is also sensitive to its initial burden, and the graft model overpredicts the increase in staining from 4 to 16 weeks. The interpretation of these comparisons depends especially on the rate of homogeneous nucleation and the relationship between deposit size and visibility.

The decisive observation would follow an individual site from cargo release to a growing extracellular deposit while measuring the soluble Aβ available there. Together with counts and sizes across the graft, that sequence would connect what the migrating cell carried to what the tissue section eventually reveals.

## Data Availability Statement

The MATLAB implementation and supporting files are deposited in a public Zenodo repository [41]. The package contains twenty MATLAB files, stored calibration results and a README describing each file. It includes the solver, model routines, calibration, diagnostics and a figure script that reproduces Figs. 1–9 and S1–S3, together with a console log.

Experimental values from d’Errico et al. [1] are collected in p210_data.*m*, with the source figure panel identified for each value. All come from the published Source Data files; none was digitized from figures. Independent literature inputs are cited in the parameter tables.

The code retains the alternative observation rules. The routine p210_readouts refits $k_a$, $c_F$ and $m_{\text{seed}}$ to the same three targets for each rule and prints Table S3. The routines p210_irf8 and p210_lesioncases print the alternative $\text{Irf8}^{-/-}$ representations in Table S2 and the lesion cases in Table S4, respectively.

## Author Contribution Statement

AVK is the sole author of this paper.

## Funding Statement

National Science Foundation (Grant No. DMS-2451660; Funder ID: 10.13039/100000146).

Alexander von Humboldt Foundation through the Humboldt Research Award (Funder ID: 10.13039/100005156).

## Conflict of Interest

The author declares no competing interests.

## Ethics Statement

Not applicable.

# Microglia deliver the seeds and diffusion delivers most of the mass: a model of amyloid-β propagation into neural grafts

**Andrey V. Kuznetsov**

*Department of Mechanical and Aerospace Engineering, North Carolina State University, Raleigh, NC 27695-7910,* USA. Email: avkuznet@ncsu.edu

# Supplementary Materials

## S1 Why do deposits concentrate near the graft rim?

Soluble Aβ reaches the center of the graft. Why, then, does staining remain strongest near its edge? In the model, microglia enter from the host and can release cargo as soon as they cross the boundary. Deposits that start near the rim have more time to accumulate soluble Aβ.

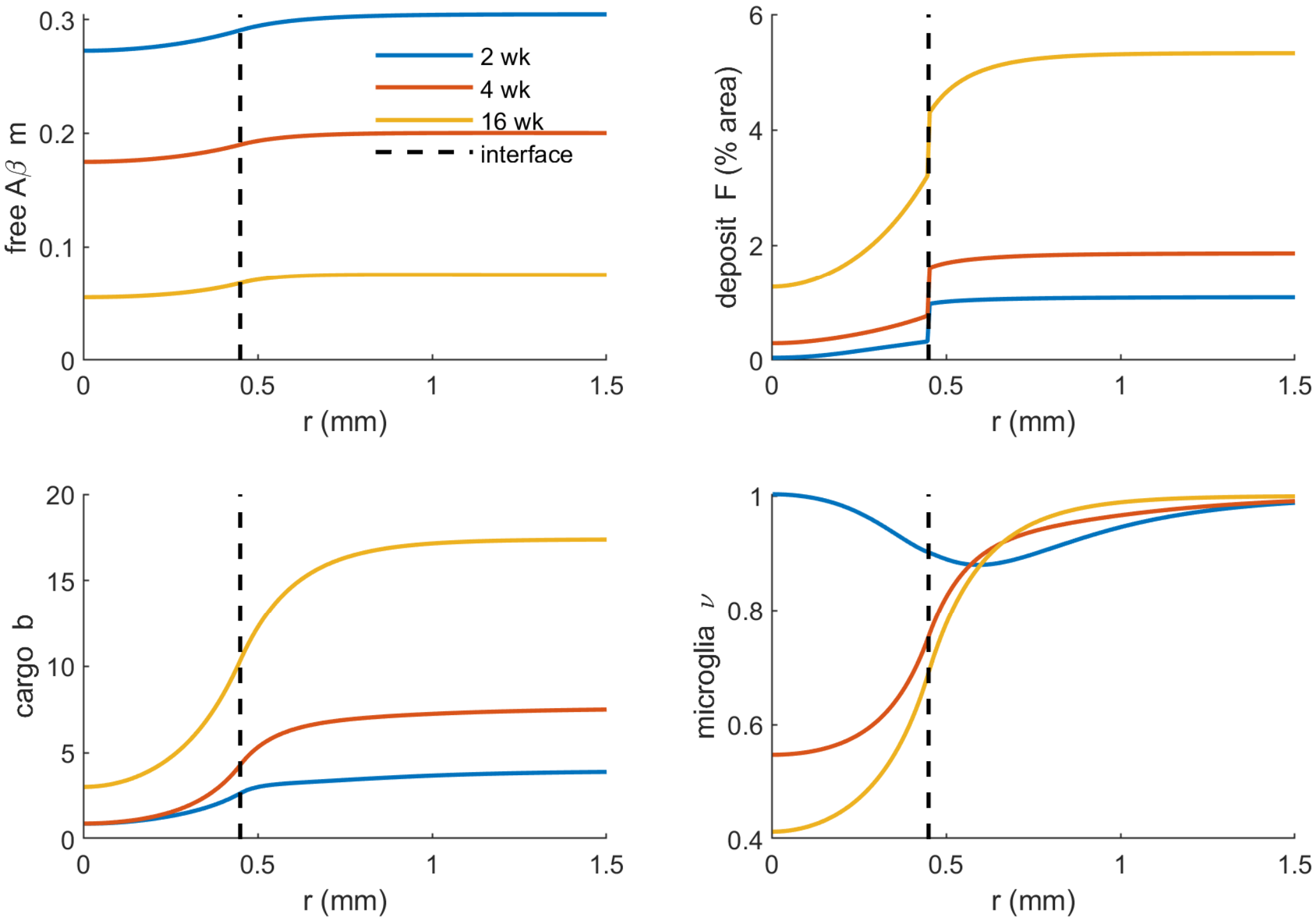

**Figure S1.** How Aβ and microglia are distributed at 2, 4 and 16 weeks. Follow each curve from the graft center ($r = 0$) to the dashed boundary at 0.45 mm and then into the host. Soluble Aβ (upper left) varies little across the graft because its screening length exceeds the graft radius. Intracellular cargo (lower left) and deposited Aβ (upper right) both increase toward the rim. The lower right panel shows microglial density. At 2 weeks, the center already contains many cells, yet they carry little Aβ.

# S2 How sensitive are the predictions to the numerical grid?

We divided the radial domain into 200, 400 or 800 grid cells and repeated the graft calculation. Increasing the number of grid cells fourfold changed the predicted stained area by only 0.3% at 4 weeks and 0.1% at 16 weeks. The main simulations use 400 grid cells (§3.7).

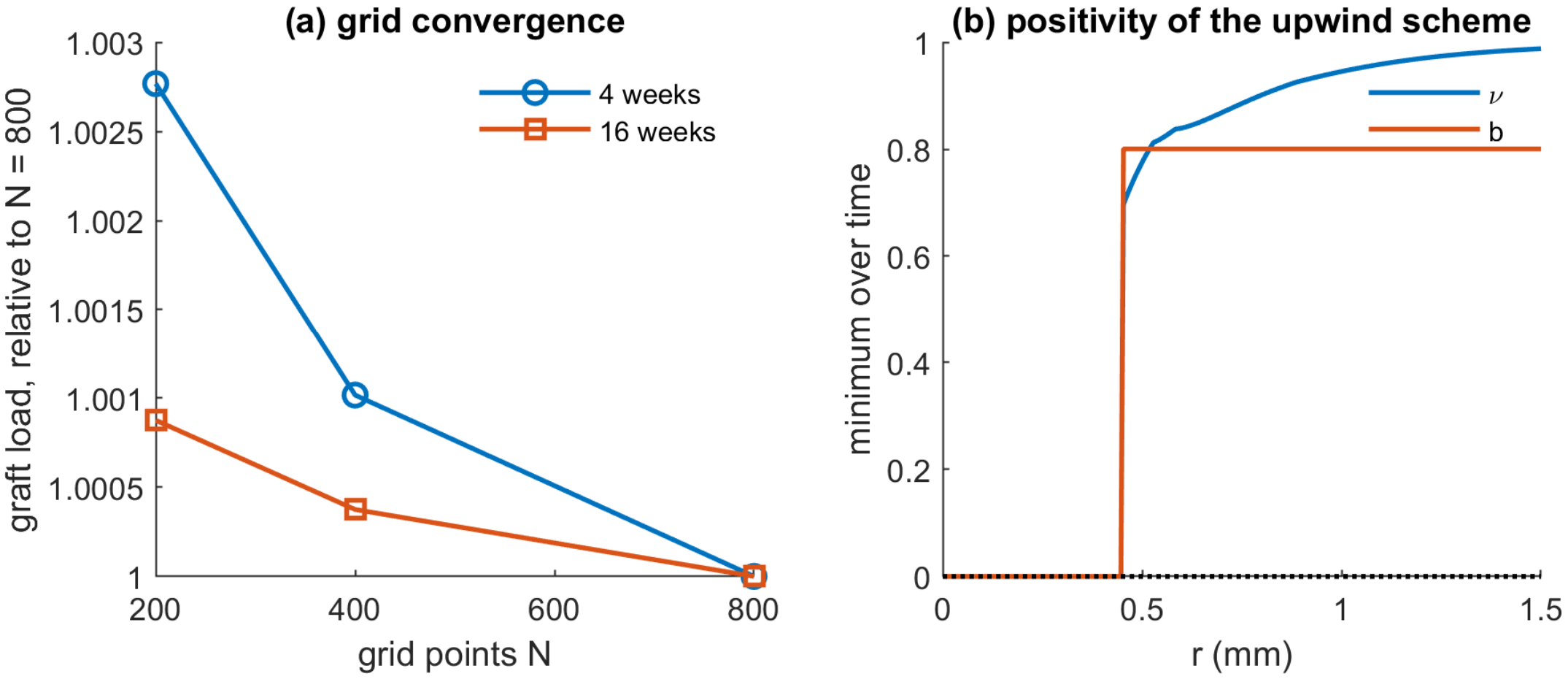

**Figure S2.** Grid refinement and nonnegativity. (a) Each point gives the graft load divided by the result with 800 grid cells at the same time. A ratio of 1 indicates agreement. The difference between the coarsest and finest grids is about 0.002 percentage points at both times. Its relative size falls as the graft load grows about fourfold. (b) At each radius, the curves show the lowest microglial density and intracellular cargo reached during the simulation. Both remained nonnegative in these runs. These checks do not establish that the time-discretized scheme preserves nonnegativity in all cases.

The solver also follows processes that occur on different timescales. The clearance time for soluble Aβ is $1/\lambda_m \approx 0.12$ days, whereas recruitment and deposit growth evolve over weeks. We integrate the soluble concentration over time so that the model resolves its rapid initial adjustment. Specifying which entries of the Jacobian can be nonzero reduces the cost of solving the stiff equations. A baseline run takes about 1.7 s.

# S3 Which conclusions depend on the model assumptions?

## S3.1 What controls the stained area at 4 weeks?

Two processes can change how much of a graft stains for Aβ. The supply of soluble Aβ affects how fast a deposit grows. The arrival of microglia carrying aggregates affects where and when growth can start. We first vary the parameters governing each process separately.

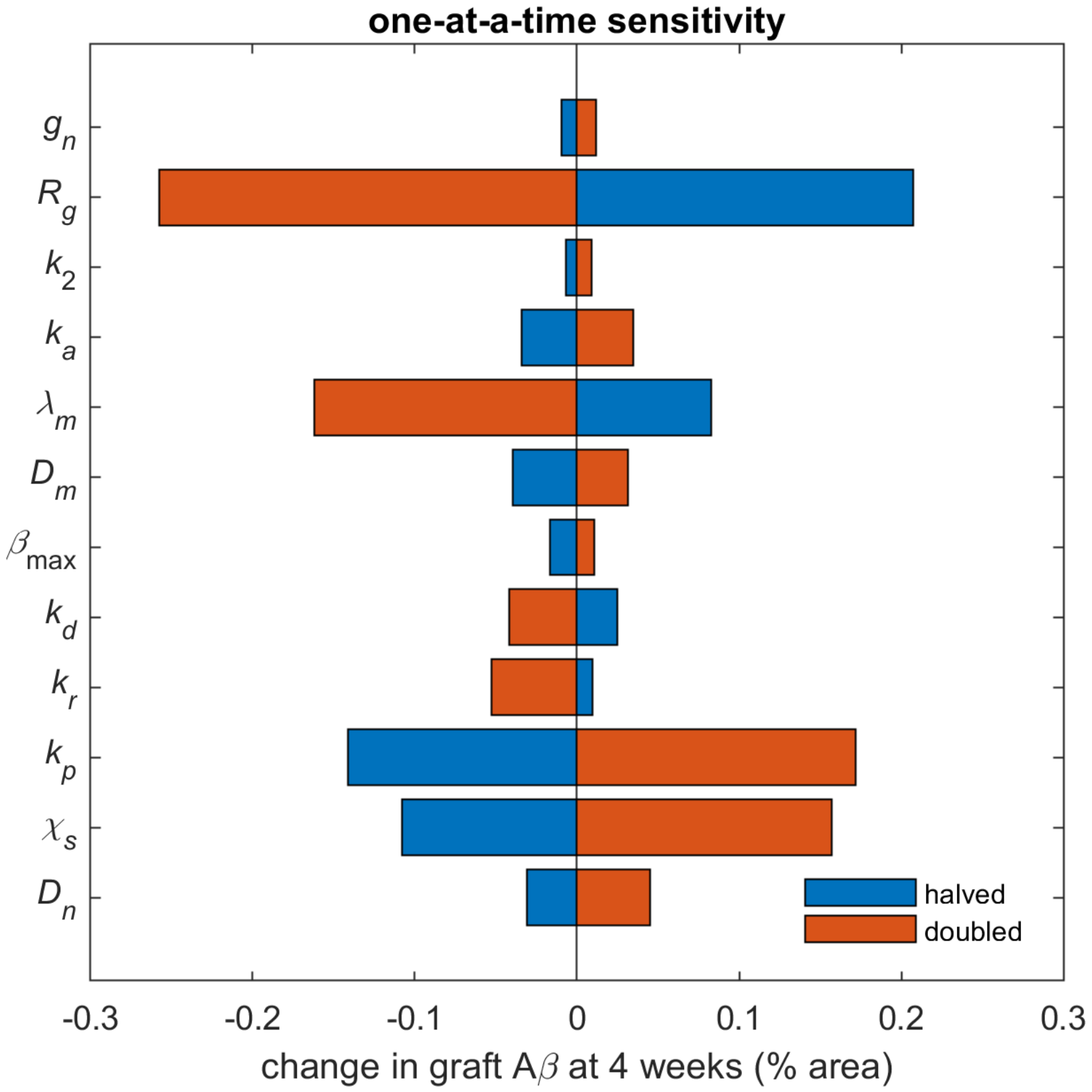

**Figure S3.** Change in stained graft area at 4 weeks. Each bar shows the difference from the baseline load of 0.586%, in percentage points, after halving (blue) or doubling (orange) one input. Bars to the right indicate more staining. Tables 2 and 3 define the parameters.

Graft radius $R_g$ and clearance rate $\lambda_m$ determine how far soluble Aβ must travel and how long it remains available (Fig. S3). Increasing the radius puts more of the graft farther from the host. Faster clearance removes soluble Aβ before it can travel as far. Both changes reduce staining. Greater fibrillar uptake $k_p$ lets cells carry more Aβ, and stronger chemotaxis $\chi_s$ brings cells in earlier. Both increase staining. Four other inputs have smaller effects. Two are the rate constants of deposit growth in Eq. (2): the elongation coefficient $k_a$, for the attachment of soluble Aβ to existing deposits, and $k_2$, for secondary nucleation on their surfaces. The other two are $g_n$, the rate at which microglial density returns to its carrying capacity, and $\beta_{\text{max}}$, the most Aβ that a cell can hold. Halving or doubling $k_2$, $g_n$ or $\beta_{\text{max}}$ changes the graft load by about 3% or less (Table S1). Table S1 has no row for $k_a$, because $k_a$ is fitted (Table 2); in Fig. S3, halving or doubling it changes the graft load by about 0.03 percentage points. These comparisons vary one input at a time, so they leave open how changes might offset one another.

Which assumptions matter most for the comparison with $Irf8^{-/-}$ mice? Table S1 shows the largest shifts in the load ratio when we vary fibrillar uptake $k_p$, initial host burden $F_h$ or the half-visibility mass $\mu_{\mathrm{det}}$ relative to $m_{\mathrm{seed}}$. For example, doubling the mass required for half visibility lowers the predicted ratio from 0.258 to 0.110. The smaller deposits in depleted grafts then contribute less stain. Doubling $k_p$ also raises the predicted host stained-area ratio after 95% depletion from 1.05 to 1.09. The host experiment counted plaques, a different measure of burden.

The time that cargo remains inside a cell affects how far it can travel. We examined two additional rates suggested by the retention of Aβ in cultured microglia.

In Eq. (7), cells lose cargo by degradation and release at the combined rate $(k_d + k_r)\, b$. If uptake stops and transport is neglected, Eq. (7) reduces to $\partial b/\partial t = -(k_d + k_r)\, b$, with the solution $b(t) = b(0) \exp[-(k_d + k_r)\, t]$. The fraction of cargo still inside the cells after 3 days is therefore $\exp[-(k_d + k_r) \times 3 \text{ days}]$. With the baseline rates, $k_d = 0.03$ $\mathrm{day}^{-1}$ and $k_r = 0.30$ $\mathrm{day}^{-1}$, this fraction is 0.37. With degradation at $k_d = 0.03$ $\mathrm{day}^{-1}$ and release at $k_r = 0.05$ $\mathrm{day}^{-1}$, it is about 0.79, compared with more than 80% retained in culture [24]. We varied the rates separately. Slower release ($k_r = 0.05$ $\mathrm{day}^{-1}$) gives a 4-week control load of 0.523% and an $Irf8^{-/-}$ load ratio of 0.230. Faster degradation ($k_d = 0.07$ $\mathrm{day}^{-1}$) gives 0.531% and 0.235. Across the reported input changes, cells account for 12.5–17.7% of cumulative net Aβ entry by 16 weeks.

**Table S1.** Sensitivity to assumed inputs. Each row below the baseline shows the effects of halving and doubling one input from Table 3 without recalibration. The first two results give the percentage of the control graft area stained at 4 weeks. The last two divide the $Irf8^{-/-}$ graft load by the corresponding control load. The measured ratio was 0.244 ± 0.061.

| Assumed input | Control area (%) at half the input | Control area (%) at twice the input | $Irf8^{-/-}$ ratio at half the input | $Irf8^{-/-}$ ratio at twice the input |
| --- | --- | --- | --- | --- |
| baseline (no change) | 0.586 | 0.586 | 0.258 | 0.258 |
| $\rho$ | 0.605 | 0.547 | 0.267 | 0.238 |
| $v_{\mathrm{max}}$ | 0.529 | 0.613 | 0.279 | 0.250 |
| $k_2$ | 0.578 | 0.594 | 0.257 | 0.260 |
| $m_c$ | 0.581 | 0.590 | 0.267 | 0.250 |
| $k_1$ | 0.586 | 0.586 | 0.258 | 0.258 |
| $\sigma$ | 0.586 | 0.586 | 0.258 | 0.258 |
| $k_d$ | 0.610 | 0.544 | 0.267 | 0.241 |
| $k_r$ | 0.595 | 0.532 | 0.270 | 0.232 |
| $k_p$ | 0.444 | 0.757 | 0.160 | 0.344 |
| $k_u$ | 0.561 | 0.632 | 0.244 | 0.282 |
| $\beta_{\mathrm{max}}$ | 0.568 | 0.596 | 0.250 | 0.263 |
| $F_h$ | 0.449 | 0.771 | 0.332 | 0.135 |
| $m_h$ | 0.582 | 0.595 | 0.255 | 0.263 |
| $g_n$ | 0.575 | 0.597 | 0.266 | 0.252 |
| $\mu_{\mathrm{det}}/m_{\mathrm{seed}}$ | 0.507 | 1.201 | 0.329 | 0.110 |
| $D_s$ | 0.667 | 0.501 | 0.290 | 0.212 |
| $\lambda_s$ | 0.618 | 0.546 | 0.278 | 0.232 |
| $\tau_s$ | 0.499 | 0.692 | 0.211 | 0.305 |

## S3.2 Can the same cell count conceal different histories of Aβ delivery?

Every simulation in Table S2 ends with 69 microglia $mm^{-2}$ in the $Irf8^{-/-}$ graft at 4 weeks, or 0.133 of control. Consider two cases with a host density of 0.825 of control and cargo retained in the tissue. Reducing graft capacity gives a load ratio of 0.908. Reducing motility gives 0.049. In the first case, many cells can enter and leave cargo behind. In the second, few loaded cells reach the graft. The corresponding ratios of cumulative cargo entry are 0.725 and 0.045.

To match the graft count, we adjust either the carrying capacity $f_{\nu,\text{graft}}$ or a common multiplier on random motility $D_n$ and chemotactic sensitivity $\chi_s$ (§§4 and 5.4). The graft load remains a prediction. We also vary the fate of cargo when the population decreases. If cargo leaves with the cells, we refit $k_a$, $c_F$ and $m_{\text{seed}}$ to their original targets and use that model’s control for the ratios.

The last six rows examine cells carrying 0.663 of the control amount of Aβ in the host. Under uniform density reduction, we reach this value in three ways. We divide uptake by 1.76, multiply the degradation rate $k_d$ by 10 or multiply the release rate $k_r$ by 1.94. Each change leaves a different amount of cargo available for delivery.

**Table S2.** Delivery and deposition in $Irf8^{-/-}$ mice at the same 4-week graft cell density, 69 cells per $mm^2$ of tissue section (§3.3). Host density, cargo per cell, graft load and cumulative cargo entry are ratios to control. The measured load ratio was $0.244 \pm 0.061$. Weak chemotaxis uses the lesion multiplier of 0.19 on $\chi_s$. A lower graft capacity reduces $f_{\nu,\text{graft}}$ [Eq. (4)]. “Stays” means that cargo remains in tissue when the logistic term removes cells. “Leaves” means that cargo exits with them.

| Host cell ratio | How graft density is reduced | Fate of cargo | Host cargo per cell | Cells $mm^{-2}$ at 2 weeks | Load ratio at 4 weeks | Cargo entry ratio |
| --- | --- | --- | --- | --- | --- | --- |
| **Host cargo per cell unchanged. When the logistic term of Eq. (4) removes cells, their cargo stays in the tissue, shared among the remaining cells.** | | | | | | |
| 0.133 | uniform reduction (main text) | stays | unchanged | 106 | 0.258 | 0.167 |
| 0.355 | reduced graft capacity | stays | unchanged | 98 | 0.565 | 0.366 |
| 0.355 | reduced graft capacity, weak chemotaxis | stays | unchanged | 78 | 0.287 | 0.239 |
| 0.355 | reduced motility | stays | unchanged | 59 | 0.062 | 0.055 |
| 0.825 | reduced graft capacity | stays | unchanged | 92 | 0.908 | 0.725 |
| 0.825 | reduced graft capacity, weak chemotaxis | stays | unchanged | 76 | 0.528 | 0.464 |
| 0.825 | reduced motility | stays | unchanged | 51 | 0.049 | 0.045 |
| 1.0 | reduced graft capacity | stays | unchanged | 91 | 1.003 | 0.844 |
| 1.0 | reduced graft capacity, weak chemotaxis | stays | unchanged | 76 | 0.599 | 0.542 |
| 1.0 | reduced motility | stays | unchanged | 50 | 0.046 | 0.043 |
| **Host cargo per cell unchanged. When the logistic term of Eq. (4) removes cells, their cargo is removed with them.** | | | | | | |
| 0.133 | uniform reduction (main text) | leaves | unchanged | 106 | 0.258 | 0.162 |

| Host cell ratio | How graft density is reduced | Fate of cargo | Host cargo per cell | Cells $mm^{-2}$ at 2 weeks | Load ratio at 4 weeks | Cargo entry ratio |
|---|---|---|---|---|---|---|
| 0.355 | reduced graft capacity | leaves | unchanged | 98 | 0.379 | 0.398 |
| 0.355 | reduced graft capacity, weak chemotaxis | leaves | unchanged | 78 | 0.245 | 0.271 |
| 0.355 | reduced motility | leaves | unchanged | 59 | 0.074 | 0.052 |
| 0.825 | reduced graft capacity | leaves | unchanged | 92 | 0.430 | 0.883 |
| 0.825 | reduced graft capacity, weak chemotaxis | leaves | unchanged | 76 | 0.312 | 0.617 |
| 0.825 | reduced motility | leaves | unchanged | 51 | 0.058 | 0.042 |
| 1.0 | reduced graft capacity | leaves | unchanged | 91 | 0.438 | 1.054 |
| 1.0 | reduced graft capacity, weak chemotaxis | leaves | unchanged | 76 | 0.324 | 0.747 |
| 1.0 | reduced motility | leaves | unchanged | 50 | 0.055 | 0.040 |
| **Host cargo per cell reduced to 0.663 of control.** | | | | | | |
| 0.133 | uniform reduction (main text) | stays | 0.663, lower uptake | 106 | 0.118 | 0.101 |
| 0.133 | uniform reduction (main text) | stays | 0.663, faster degradation | 106 | 0.081 | 0.125 |
| 0.133 | uniform reduction (main text) | stays | 0.663, faster release | 106 | 0.212 | 0.123 |
| 0.825 | reduced graft capacity, weak chemotaxis | leaves | 0.663, lower uptake | 76 | 0.192 | 0.384 |
| 0.825 | reduced graft capacity, weak chemotaxis | leaves | 0.663, faster degradation | 76 | 0.200 | 0.436 |
| 0.825 | reduced graft capacity, weak chemotaxis | leaves | 0.663, faster release | 76 | 0.315 | 0.421 |

## S3.3 How does the visibility of deposits affect the conclusions?

A small deposit may contain Aβ before it produces a visible stain. Table S3 asks whether the model still predicts the same sequence of events when we change how we convert deposit mass and number to stained area (§§3.3 and 7.1).

All seven rules predict earlier detection at the rim (0.71–1.14 weeks) than near the center (1.61–2.35 weeks). The baseline times are 1.00 and 2.08 weeks. When cells migrate without taking up or releasing Aβ (inert carriers), staining stays below $10^{-8}$% of graft area at 16 weeks under every rule. With active carriers, cells supply 10.3–12.6% of net Aβ entry by 4 weeks. The predicted area stained at 16 weeks is more sensitive to the choice of rule, ranging from 1.83% to 4.66%.

For each rule, we refit $k_a$, $c_F$ and $m_{\text{seed}}$ to the same targets. These are 80% depletion of soluble Aβ in the host, 0.586% stained area in control grafts at 4 weeks and a BLZ945 load ratio of 0.256. We hold chemotactic sensitivity and the graft density ratio fixed. We allow only values of $m_{\text{seed}}$ for which deposits in the reference host are at least half visible.

**Table S3.** How the rule for measuring stained area changes the predictions. The first row uses Eq. (14). The next six vary section geometry, visibility or the contribution of intracellular cargo. $T$ is section thickness. Load ratios compare each group with its own control at 4 weeks. The asterisk marks the closest attainable BLZ945 ratio (0.206) for the planar rule. Carrier share is the percentage of cumulative net Aβ entry carried by cells at 4 and 16 weeks, respectively. The measured graft loads at 2 and 16 weeks come from a separate cohort (Extended Data Fig. 1c of d’Errico et al. [1]).

| Rule for stained area | BLZ945 ratio | $Irf8^{-/-}$ ratio | Aged ratio | Graft at 2 weeks (%) | Graft at 16 weeks (%) | Host at 4 weeks (%) | Carrier share (%) at 4 and 16 weeks |
|---|---|---|---|---|---|---|---|
| Eq. (14), as in the main text | 0.256 | 0.258 | 0.258 | 0.233 | 2.40 | 1.85 | 10.5; 15.4 |
| Section relation, $T = 25$ µm | 0.256 | 0.258 | 0.375 | 0.224 | 3.11 | 2.26 | 10.7; 15.5 |
| Planar section, $T = 0$ (area proportional to mass) | 0.206* | 0.208 | 1.25 | 0.185 | 4.66 | 3.21 | 11.8; 15.9 |
| Eq. (14), visibility exponent 2 instead of 3 | 0.256 | 0.258 | 0.619 | 0.228 | 2.42 | 1.88 | 10.7; 15.5 |
| Eq. (14), visibility exponent 6 instead of 3 | 0.256 | 0.259 | 0.014 | 0.239 | 2.40 | 1.85 | 10.3; 15.3 |
| Eq. (14), cargo read through the same visibility rule | 0.256 | 0.258 | 0.257 | 0.233 | 2.40 | 1.86 | 10.5; 15.4 |
| Eq. (14), all cargo read as stained area | 0.256 | 0.257 | 1.69 | 0.382 | 1.83 | 1.67 | 12.6; 16.2 |
| Measured | 0.256 ± 0.083 | 0.244 ± 0.061 | 0.177 ± 0.134 | 0.198 ± 0.075 | 1.924 ± 0.519 | not measured | not measured |

### S3.4 Why does the starting Aβ burden matter after a laser lesion?

The fold change is the ratio of the final signal to its starting value. With the same initial staining in both genotypes (0.073% of the window), the model gives a 2.88-fold rise in $Irf8^{-/-}$ mice at 24 h. Starting instead from the 0.007% implied by the $Irf8^{-/-}$ data raises the fold change to 15.4. Control mice still have 2.5 times as much Aβ in the window at 24 h. A larger fold increase can therefore accompany a smaller final amount (§7.2).

All $Irf8^{-/-}$ simulations start with 0.825 times the control cell count in the window. We fit chemotaxis to the observed 1.18-fold increase in cells at 24 h. In the reduced-motility cases, the fitted multiplier applies to both $D_n$ and $\chi_s$. We also repeat the changes that gave a host cargo ratio of 0.663 in the graft calculation. Dividing uptake by 1.76, multiplying $k_d$ by 10 or multiplying $k_r$ by 1.94 gives ratios of 0.54–0.57 in the lesion geometry.

The last two columns of Table S4 show why both comparisons matter. With lower uptake and reduced motility, the model predicts a 5.60-fold increase in $Irf8^{-/-}$ mice, close to the measured mean of 6.45 ± 6.24. Yet the model predicts that the control window contains 8.1 times as much Aβ as the $Irf8^{-/-}$ window at 24 h, compared with 15.0 times as much in the experiment.

For comparison, the control simulation starts at 0.073% stained area and gives a 3.43-fold rise at 6 h and a 4.88-fold rise at 24 h. Halving or doubling the starting area changes the 24-h increase to 8.41-fold or 3.00-fold, respectively.

**Table S4.** Aβ accumulation after a laser lesion in $Irf8^{-/-}$ mice. We use a fixed control baseline of 0.073% for all rows. The baseline is the percentage of the imaging window stained before injury. Surrounding tissue starts at 3.5% unless indicated. Cargo per cell refers to this tissue before injury, relative to control. The last two columns give the ratio of the control ($Irf8^{+/+}$) value to the $Irf8^{-/-}$ value at 24 h. One compares fold changes and the other compares final amounts. For the latter, the model uses mean intracellular plus deposited Aβ ($b + F$) in the window. The experiment uses Thiazine Red area (Fig. 3c of d’Errico et al. [1]).

| $Irf8^{-/-}$ scenario | Initial area (%) | Factor on $\chi_s$ | Cargo per cell | Aβ fold rise at 6 h | Aβ fold rise at 24 h | Ratio of fold changes | Ratio of final amounts |
|---|---|---|---|---|---|---|---|
| **Changing the initial Aβ burden in the imaging window** | | | | | | | |
| as in the main text | 0.073 | 0.19 | 1.00 | 2.02 | 2.88 | 1.70 | 1.7 |
| own baseline | 0.007 | 0.19 | 1.00 | 8.91 | 15.4 | 0.32 | 2.5 |
| intermediate baseline | 0.023 | 0.19 | 1.00 | 4.03 | 6.54 | 0.75 | 2.3 |
| **Changing uptake, degradation, release or motility at the lower baseline** | | | | | | | |
| own baseline, lower uptake | 0.007 | 0.19 | 0.57 | 6.28 | 10.8 | 0.45 | 4.2 |
| own baseline, faster degradation | 0.007 | 0.19 | 0.55 | 6.00 | 9.64 | 0.51 | 4.7 |
| own baseline, faster release | 0.007 | 0.19 | 0.54 | 6.13 | 11.0 | 0.44 | 4.2 |
| own baseline, reduced motility | 0.007 | 0.13 | 1.00 | 4.52 | 7.78 | 0.63 | 5.0 |
| own baseline, reduced motility, lower uptake | 0.007 | 0.13 | 0.57 | 3.36 | 5.60 | 0.87 | 8.1 |
| own baseline, reduced motility, faster degradation | 0.007 | 0.13 | 0.55 | 3.22 | 4.98 | 0.98 | 9.1 |
| **Reducing the Aβ burden in the surrounding tissue** | | | | | | | |
| own baseline, surrounding load 0.34% of area | 0.007 | 0.19 | 0.13 | 2.08 | 3.26 | 1.50 | 11.9 |
| own baseline, surrounding load 0.34%, reduced motility | 0.007 | 0.13 | 0.13 | 1.53 | 2.27 | 2.15 | 17.0 |
| **Experimental comparison** | | | | | | | |
| Measured | 0.007 (implied) | not measured | 0.663 (host cortex) | 1.02 ± 0.25 | 6.45 ± 6.24 | 1.46 | 15.0 |

## S4 Reproducing the figures and tables in MATLAB

In base MATLAB, open the folder containing p210_calibrate.m in the Zenodo package [41]. Run the commands below in order. Calibration writes the parameter file used by the remaining scripts.

```
p210_calibrate   % Fit the parameters and write p210_fitted.mat
run_all          % Print the main numerical results
make_figures     % Write Figs. 1–9 and S1–S3 to ../figures
p210_assumed     % Reproduce Table S1 and the additional rate checks
p210_irf8        % Reproduce Table S2 for alternative Irf8 scenarios
p210_readouts    % Reproduce Table S3 for the seven staining rules
p210_lesioncases % Reproduce Table S4 for the laser lesion scenarios
```

Compare the numerical output with run_all_output.txt in the code folder. On a desktop computer, calibration took about 4 min and figure generation about 90 s.